\documentclass[a4paper,11pt]{article}
\pdfoutput=1 
\usepackage{jheppub} 
\usepackage[numbers,sort&compress]{natbib}
\usepackage{amssymb}   
\usepackage{slashed}   
\usepackage{amsmath}   

\usepackage{graphicx}
\usepackage{dcolumn}
\usepackage{bm}

\usepackage{hyperref}
\usepackage{slashed}
\usepackage{multirow}

\usepackage{subfigure}
\usepackage{float}
\usepackage{amsmath}
\usepackage{bbm}

\newcounter{YJC}
\makeatletter
\DeclareRobustCommand{\yjc}[2]{%
\begingroup
\ifmeasuring@
  \edef\yjcnumber{\number\numexpr\value{YJC}+1\relax}%
\else
  \edef\yjckey{\pdfmdfivesum{\detokenize{#1}\detokenize{#2}}}%
  \@ifundefined{yjc@number@\yjckey}{%
    \stepcounter{YJC}%
    \expandafter\xdef\csname yjc@number@\yjckey\endcsname{\theYJC}%
  }{}%
  \edef\yjcnumber{\csname yjc@number@\yjckey\endcsname}%
\fi
\textcolor[rgb]{1,0,0}{\ensuremath{\boldsymbol{[Y\yjcnumber]}}}\hspace*{0.08cm}%
{\color[rgb]{1,0,0}#1}\hspace*{0.08cm}%
{\color[rgb]{0,0,1}#2}%
\endgroup}
\let\yjc@tableofcontents\tableofcontents
\renewcommand{\tableofcontents}{%
\begingroup
\def\yjc##1##2{##2}%
\yjc@tableofcontents
\endgroup}
\makeatother
\begin{document}

\title{QCD on Rotating Lattice with Wilson-Dirac Fermions}

\vskip 0.25cm

\date{\today}

\author[a,b]{Ji-Chong Yang}
\emailAdd{yangjichong@lnnu.edu.cn}
\affiliation[a]{Department of Physics, Liaoning Normal University, Dalian 116029, China,}
\affiliation[b]{Center for Theoretical and Experimental High Energy Physics, Liaoning Normal University, Dalian 116029, China.}
\author[c,d,e]{Xu-Guang Huang}
\emailAdd{huangxuguang@fudan.edu.cn}
\affiliation[c]{Physics Department and Center for Particle Physics and Field Theory, Fudan University, Shanghai 200438, China,}
\affiliation[d]{Key Laboratory of Nuclear Physics and Ion-beam Application (MOE), Fudan University, Shanghai 200433, China,}
\affiliation[e]{Shanghai Research Center for Theoretical Nuclear Physics, Natural Science Foundation of China and Fudan University, Shanghai 200438, China}

\abstract{Rotation affects Quantum Chromodynamics (QCD) phases, such as confinement and chiral symmetry breaking. Using lattice QCD simulations, we study how rotation influence QCD phase transitions. Adopting $N_f = 2$ dynamical Wilson-Dirac fermions under a Dirichlet boundary condition, we investigate rotational effects by employing imaginary angular velocities and varying lattice parameters. Our results indicate that real rotation strengthens both confinement and chiral symmetry breaking, consistent with earlier lattice results. Furthermore, we observe that both chiral condensate and Polyakov loop are affected by rotation through local linear velocity, indicating that rotational effects are local. We map critical angular velocities and temperatures to construct phase diagrams in the $\Omega^I - T$ and $v^I - T$ planes, where $\Omega^I$ and $v^I=\Omega^I r$ denote imaginary angular velocity and linear velocity, respectively. Orbital and spin angular momenta, moment of inertia are also studied.
}

\maketitle

\section{\label{sec:introduction}Introduction}

At heavy-ion colliders, off-central collisions produce a state of rapidly rotating quark-gluon matter~\cite{Deng:2016gyh,Jiang:2016woz,Deng:2020ygd}. 
This rapid rotation significantly affects the phase structure of quark-gluon matter~\cite{Fukushima:2018grm,Chen:2021aiq} and may influence the location of the critical endpoint, a subject of considerable theoretical and experimental interest in recent years~\cite{Luo:2017faz,Bzdak:2019pkr,Du:2024wjm}. As an extreme condition, rapid rotation (and its local realization in fluid, the vorticity) can induce various novel dynamical phenomena, such as chiral vortical effect~\cite{Erdmenger:2008rm,Banerjee:2008th,Son:2009tf}, chiral vortical waves~\cite{Jiang:2015cva,Morales-Tejera:2024uzg,Morales-Tejera:2024mtx},  Kelvin-Helmholtz instability~\cite{Csernai:2011qq}, novel chiral instabilities~\cite{Wang:2023imu,Das:2025kgq,Wang:2025bfe,Wang:2026lzk}, and spin polarization phenomena in heavy-ion collisions~\cite{Becattini:2024uha,Niida:2024ntm,Huang:2024ffg}. It is also closely linked to the properties of rotating compact stars~\cite{Watts:2016uzu,Paschalidis:2016vmz}.
Therefore, the study of phase structure of rotating quantum chromodynamics (QCD) matter has attracted significant attention in recent years~\cite{Chen:2015hfc,Jiang:2016wvv,Chernodub:2016kxh,Ebihara:2016fwa,Chernodub:2017ref,Huang:2017pqe,Liu:2017spl,Wang:2018sur,Wang:2018zrn,Zhang:2018ome,Wang:2019nhd,Chen:2019tcp,Cao:2019ctl,Chen:2020ath,Chernodub:2020qah,Nishimura:2020odq,Fujimoto:2021xix,Jiang:2021izj,Eto:2021gyy,Mehr:2022tfq,Chen:2022smf,Chen:2022mhf,Chernodub:2022veq,Ghalati:2023npr,Chen:2023cjt,Sun:2023kuu,Mameda:2023sst,Cao:2023olg,Eto:2023tuu,Chen:2024tkr,Chen:2024jet,Jiang:2024zsw,Singha:2024tpo,Hua:2024bwn,Nunes:2024hzy,Morales-Tejera:2025qvh,Kuboniwa:2025vpg,Fukushima:2025hmh,Kawaguchi:2025mkh,Kiefer:2025xdp,Zhu:2025pxh,Junqueira:2025evt,Chen:2026ced,Zhang:2026ctc,Long:2026rlc,Mameda:2026kyp,Gecic:2026iry,Braguta:2020biu,Braguta:2021jgn,Braguta:2023yjn,Yang:2023vsw,Braguta:2023tqz,Braguta:2023iyx}; for introductory reviews, see Refs.~\cite{Fukushima:2018grm,Chen:2021aiq}.
A recent lattice review also covers rotation and quark spin polarization~\cite{Ding:2026gao}.
Recent first-principles lattice studies have reported spatially mixed confinement and deconfinement in rotating gluon plasma and examined static quark--antiquark interactions in rotating SU(3) gluodynamics~\cite{Braguta:2026ofc,Ding:2026gtv}.

A major challenge arises from the conflicting results between phenomenological models and lattice QCD regarding the influence of rotation on confinement-deconfinement and chiral symmetry transitions. Most model calculations show that rotation tends to restore chiral symmetry (see, e.g., Refs.~\cite{Chen:2015hfc,Jiang:2016wvv,Chernodub:2016kxh,Chen:2023cjt}) and to drive  deconfinement phase transition (see, e.g., Refs.~\cite{Chen:2020ath,Fujimoto:2021xix,Chernodub:2020qah}), while lattice QCD suggests the opposite~\cite{Braguta:2020biu,Braguta:2021jgn,Yang:2023vsw}.
A leading-order strong-coupling expansion instead finds a decrease in the deconfinement temperature with real angular velocity, opposite to numerical simulations. Its authors suggest that the discrepancy may reflect limitations of the expansion~\cite{Wang:2025mmv}. 
Because real rotation causes a sign problem~\cite{Yamamoto:2013zwa}, lattice studies often use imaginary rotation and then apply analytic continuation. Imaginary rotation is usually introduced via a rotating coordinate~\cite{Yamamoto:2013zwa,Braguta:2020biu,Braguta:2021jgn,Yang:2023vsw}, but can also be implemented with rotwisted boundary conditions. The latter allows only large imaginary angular velocities and indicates that strong real rotation enhances deconfinement through a Tolman-Ehrenfest effect~\cite{Chernodub:2022veq}. These two lattice approaches need not conflict. Rotwisted boundaries use much larger imaginary angular velocities ($\Omega^I/T=k\pi/2$ with $k=0,1$) than rotating-coordinate simulations. Since the partition function is periodic in imaginary rotation, trends at small $\Omega^I$ can reverse at large $\Omega^I$. Thus, the two methods may probe regions before and after this reversal. Furthermore, Taylor expansion method, which assumes the angular velocity dependence of the partition function starts from the quadratic order~\cite{Yang:2023vsw}, agrees with analytic continuation from small-$\Omega^I$ lattice result. We note that the analyticity of the partition function with respect to the angular velocity has been questioned~\cite{Ambrus:2023bid}, and further study is certainly needed.

As a step toward reconciling model predictions with lattice QCD results, this work presents lattice QCD simulations with $N_f=2$ dynamical Wilson-Dirac fermions and a Dirichlet boundary condition. Our simulation setup follows Refs.~\cite{Yamamoto:2013zwa,Yang:2023vsw}, using a rotating coordinate system to implement the imaginary rotation. We focus on the confinement-deconfinement and the chiral phase transitions in QCD matter. Our results support the findings of Refs.~\cite{Braguta:2020biu,Braguta:2021jgn,Yang:2023vsw}. Furthermore, we find that the phase transition can be effectively characterized by the linear velocity. The analysis of angular momentum decomposition also highlights the significant contribution of the surface term. 

The paper is organized as follows. Section~\ref{sec:model} reviews the simulation method in a rotating frame. Section~\ref{sec:numeralproperties} presents numerical results for the Polyakov loop and chiral condensate. Section~\ref{sec:angular} shows the angular momentum decomposition, and Sec.~\ref{sec:phasediagram} studies the phase diagram. We summarize our findings in Sec.~\ref{sec:summary}. 

\section{\label{sec:model}The lattice action}

We briefly review the methodology used in our simulation, following closely Refs.~\cite{Yamamoto:2013zwa,Braguta:2021jgn,Yang:2023vsw}, which models the fields within a rotating coordinate system that is at rest with respect to that rotating frame. The metric tensor of the rotating frame is,
\begin{equation}
\begin{split}
&g_{\mu\nu}=\left(\begin{array}{cccc} 1-r^2\Omega^2 & y\Omega & -x\Omega & 0 \\ y\Omega & -1 & 0 & 0 \\ -x\Omega & 0 & -1 & 0 \\ 0 & 0 & 0 & -1 \end{array}\right),\\
\end{split}
\label{eq.2.1}
\end{equation}
where $r=\sqrt{x^2+y^2}$ and $\Omega$ is angular velocity.
It is well known that rotation causes a sign problem~\cite{Yamamoto:2013zwa}. Therefore, imaginary rotation is used in our simulation. Using $t\to -i\tau$, $F_{0i}\to i F_{4i}$, and defining $\Omega  = i\Omega^I$, the QCD action can be written as,
\begin{equation}
\begin{split}
&S=S_G+S_F,\\
&S_G=\int d^4x\,\frac{1}{2g_{YM}^2}\biggl\{\sum _{\mu,\nu} {\rm tr}[F^2_{\mu\nu}]+2(\Omega^I)^2 {\rm tr}\left[(x F_{23}-y F_{13})^2+r^2 F_{12}^2\right]\\
&+4\Omega^I\left(x {\rm tr}[F_{41}F_{12}]+y {\rm tr}[F_{42}F_{12}]+y {\rm tr}[F_{43}F_{13}]-x {\rm tr}[F_{43}F_{23}]\right)\biggr\},\\
&S_F=\int d^4x\,\bar{\psi}D\psi,\\
&D=(\gamma _1+\gamma _4 y\Omega^I )D_x+(\gamma _2-\gamma _4 x\Omega^I )D_y + \gamma _3 D_z + \gamma _4 D_{\tau} + \frac{i}{2}\Omega^I \gamma _4\sigma ^E_{12} +  m,\\
\end{split}
\label{eq.2.2}
\end{equation}
where $F_{\mu\nu}=g_{YM}T^a F^a_{\mu\nu}$ is the gauge-field strength tensor, the Dirac gamma matrices in Eq.~(\ref{eq.2.2}) are defined in Euclidean space, and $\sigma ^E_{12}=-\sigma _{12}=i[\gamma_1,\gamma_2]/2$. 
Note that, with our Wick-rotation convention, the gauge action in Eq.~(\ref{eq.2.2}) is mapped to the corresponding expressions in Refs.~\cite{Yamamoto:2013zwa,Braguta:2020biu} under the substitution $\Omega^I\to -\Omega^I$; the same substitution maps the orbital part of the fermion action to that in Ref.~\cite{Yamamoto:2013zwa}. The spin-rotation term must additionally be compared after translating the respective conventions for $\sigma_{12}$.
It is shown in Appendix~\ref{sec.ap.1} that the action in Eq.~(\ref{eq.2.2}) corresponds to the Hamiltonian $H=H_0-\Omega J$, where $J$ is the angular momentum operator.
The discretization is the same as in Ref.~\cite{Yamamoto:2013zwa}. Defining
\begin{equation}
\begin{split}
&U_{\mu, \nu}(n)\equiv U_{\mu}(n)U_{\nu}(n+\mu)U^{-1}_{\mu}(n+\nu)U^{-1}_{\nu}(n),\\
&\bar{U}_{\mu, \nu}(n)\equiv \frac{1}{4}\left[U_{\mu,\nu}(n)+U_{\nu,-\mu}(n)+U_{-\mu,-\nu}(n)+U_{-\nu,\mu}(n)\right],\\
&V_{\mu\nu\sigma}\equiv \frac{1}{8}\left[(U_{\mu,\nu}-U_{-\mu,\nu})(U_{\nu,\sigma}-U_{\nu,-\sigma})+(U_{\mu,-\nu}-U_{-\mu,-\nu})(U_{-\nu,\sigma}-U_{-\nu,-\sigma})\right],\\
\end{split}
\label{eq.2.3}
\end{equation}
one can verify that,
\begin{equation}
\begin{split}
&\frac{1}{2g_{YM}^2}{\rm tr}[F_{\mu\nu}^2]=\frac{2}{a^4g_{YM}^2}\left(\frac{1}{2}{\rm Re}\,{\rm Tr}[1-\bar{U}_{\mu, \nu}(n)] \right)+\mathcal{O}(a^2),\\
&\frac{1}{2g_{YM}^2}{\rm tr}\left[F_{\mu\nu}F_{\nu\rho}\right]=-\frac{2}{a^4g_{YM}^2}\left(\frac{1}{4}{\rm Re}\,{\rm Tr}[V_{\mu\nu\rho}]\right)+ \mathcal{O}(a^2),\\
\end{split}
\label{eq.2.4}
\end{equation}
where $a$ is lattice spacing. 
With $\beta \equiv 2N_c / g_{YM}^2$, neglecting the higher order terms in $a$, the discretized gauge action reads,
\begin{equation}
\begin{split}
S_G&=\frac{\beta}{N_c}\sum _{n}\biggl\{\sum _{\mu >\nu}{\rm Re}\,{\rm Tr}[1-U_{\mu\nu}(n)]\\
&-\Omega^I\left(x{\rm Re}\,{\rm Tr}[V_{412}(n)+V_{432}(n)]-y{\rm Re}\,{\rm Tr}[V_{421}(n)+V_{431}(n)]\right)\\
&+(\Omega^I)^2\left(x^2{\rm Re}\,{\rm Tr}[1-\bar{U}_{23}(n)]+y^2{\rm Re}\,{\rm Tr}[1-\bar{U}_{13}(n)]\right.\\
&\left.+r^2{\rm Re}\,{\rm Tr}[1-\bar{U}_{12}(n)]-xy{\rm Re}\,{\rm Tr}[V_{132}(n)]\right)\biggr\}.\\
\end{split}
\label{eq.2.5}
\end{equation}
For Wilson-Dirac fermions, the action is,
\begin{equation}
\begin{split}
&S_F=a^4\sum _{N_f}\sum _{n,m}\bar{\psi }^{f}(n) D(n|m) \psi^f(m),\\
&D(n|m)=\delta_{n,m}-\kappa \sum _{i = 1,2,3} T_i + \kappa \gamma _4 y\Omega^I \left[U_{x}(n)\delta _{n+x,m}-U_{-x}(n)\delta _{n-x,m}\right]\\
& -\kappa \gamma _4 x\Omega^I \left[U_{y}(n)\delta _{n+y,m}-U_{-y}(n)\delta _{n-y,m}\right]  \\
&-\kappa \left[e^{\frac{i}{2}a\Omega^I \sigma ^E_{12} } (1-\gamma _4) U_{\tau}(n)\delta _{n+\tau, m} + e^{-\frac{i}{2}a\Omega^I \sigma ^E_{12} } (1+\gamma _4) U_{-\tau}(n)\delta _{n-\tau, m}\right],\\
T_{i}&\equiv (1-\gamma _i)U_{i}(n)\delta _{n+i,m}+(1+\gamma _i)U_{-i}(n)\delta _{n-i,m},\\
\end{split}
\label{eq.2.6}
\end{equation}
where $\kappa=1/\left(2am+8\right)$, the $ i\Omega^I \gamma _4\sigma ^E_{12}/2$ term in Eq.~(\ref{eq.2.2}) is discretized in the same way as a chemical potential $\mu = i\Omega^I \sigma ^E_{12}/2$ which is introduced via exponential 
factors multiplying the links~\cite{Hasenfratz:1983ba,Yamamoto:2011gk,Yamamoto:2013zwa}, the $x \Omega^I \gamma _4 D_y$ and $y \Omega^I \gamma _4 D_x$ in Eq.~(\ref{eq.2.2}) are discretized by using naive discretization.
We note that Eqs.~(\ref{eq.2.5}) and (\ref{eq.2.6}) can also be obtained by using tangent space Wick rotation~\cite{Visser:2017atf}, which uses a real angular velocity and performs analytic continuation to the vierbein, $e_0^{\mu}\to i e_0^{\mu}$.

\section{\label{sec:numeralproperties}QCD Phase transitions in rotating system}
\subsection{\label{sec:n.boundary}Lattice setup}

\begin{table}[htbp]
\begin{center}
\begin{tabular}{c|c|c|c}
\hline
$L_{x,y}$  & $18$ & $22$ & $26$\\
$L_z$  & $8$ & $10$ & $12$\\
$L_{\tau}$  & $32$ & $40$ & $48$\\
$\beta$  & $5.02$ & $5.283$ & $5.35$ \\
$\kappa$ & $0.161$ & $0.161$ & $0.161$ \\
$TU$ & $200+500$ & $300+500$ & $300+335$ \\
$am_{\pi}$ & $1.5245(19)$ & $1.1490(69)$ & $0.9117(57)$ \\
$am_{\rho}$ & $1.5845(22)$ & $1.2637(40)$ & $1.0575(23)$ \\
$a^{-1}\;({\rm MeV})$ & $481.5 \pm 1.2$ & $603.8 \pm 2.3$ & $721.5 \pm 2.1$ \\
$m_{\pi}/m_{\rho}$ & $0.962$ & $0.909$ & $0.862$ \\
\hline
\end{tabular}
\end{center}
\caption{\label{tab:matching1}The simulation parameters. 
$\beta \equiv 2N_c / g_{YM}^2$ and $\kappa=1/\left(2am+8\right)$ are parameters in Eqs.~(\ref{eq.2.5}) and (\ref{eq.2.6}).
$m_{\pi}$ and $m_{\rho}$ are masses of $\pi$ and $\rho$, respectively.
The lattice spacing $a$ is determined by matching $m_{\rho}=763\pm 1.5\;({\rm MeV})$.}
\end{table}

Denoting $L_{\mu}$ as the extent in $\mu$ direction, the simulation parameters used in this section and corresponding lattice spacings are listed in Table~\ref{tab:matching1}.
The lattice spacing is matched by measuring the mass of vector $\rho$ meson at low temperature and comparing it to $m_{\rho}=763\pm 1.5\;({\rm MeV})$~\cite{ParticleDataGroup:2018ovx}.
In matching, the usual (anti)-periodic boundary condition is employed.
We generate $TU=TU_{\rm th}+TU_{\rm mes}$ trajectories where $TU$ denotes molecular-dynamics time unit, the $TU_{\rm th}$ trajectories are for thermalization and $TU_{\rm mes}$ configurations are measured.
The statistical error is estimated as $\sqrt{2\tau _{int}}\sigma _{st}$ where $2\tau _{int}$ is the separation of trajectories such that the two configurations can be regarded as independent~\cite{Rothe:1992nt}. 
Here, $2\tau _{int}$ is calculated by using autocorrelation with $S=1.5$~\cite{Wolff:2003sm} and $\sigma _{st}$ is obtained by using jackknife method~\cite{Rothe:1992nt}.
\begin{figure}[htbp]
\begin{center}
\includegraphics[width=1.0\hsize]{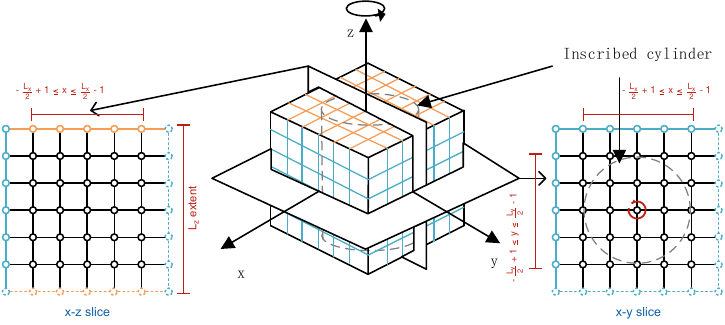}
\caption{\label{fig:lattice}An example of a $\tau$-slice of a $L_x\times L_y\times L_z\times L_{\tau}=6^3 \times L_{\tau}$ lattice to indicate the boundary condition and the rotating axis.
The bonds and sites on the surfaces parallel to the ${\bf z}$ and ${\bf \tau}$ directions~(the blue ones) are frozen by Dirichlet boundary condition while for the bonds and sites on the surfaces parallel to the ${\bf x}$ and ${\bf y}$ directions~(the orange ones) the usual (anti-)periodic boundary conditions are used. The dashed bonds and sites are not part of the lattice, but a replication of the bonds and sites according to the boundary conditions.
The rotation axis and the origin of the frame are at the center of the spatial lattice.
We also introduce the inscribed cylinder, which is a cylinder inscribed to the edge of the box containing all dynamic degrees of freedom.
Note that, different from Ref.~\cite{Yang:2023vsw} where the axis of rotation is located at the center of the central plaquette in the xy-plane, in this work the rotation axis is positioned at the central lattice site of the xy-plane.}
\end{center}
\end{figure}

When rotation is introduced, the setup of the lattice is as follows.
The coordinate origin is set to the center of the spatial lattice and at $\tau=0$.
The axis of rotation is set at the center lattice site of the ${\bf x}-{\bf y}$ plane~(see Fig.~\ref{fig:lattice}), perpendicular to the ${\bf x}-{\bf y}$ plane and crossing the origin.
Similar as Ref.~\cite{Yamamoto:2013zwa}, we use the Dirichlet boundary condition on ${\bf x}$ and ${\bf y}$ directions, and use the usual (anti-)periodic boundary condition on ${\bf z}$ and ${\bf \tau}$ direction.
An example of the lattice with $L_x\times L_y\times L_z\times L_{\tau}=6^3 \times L_{\tau}$ sites are shown in Fig.~\ref{fig:lattice}.

The simulation is taken on $18^2\times 8 \times 4$, $22^2\times 10 \times 5$, and $26^2\times 12 \times 6$ lattices with $\beta$ and $\kappa$ listed in Table~\ref{tab:matching1}.
With Dirichlet boundary condition, the number of dynamical sites is $(L_x-1)\times (L_y-1)\times L_z \times L_{\tau}$, and the extent of the lattice with dynamical degrees of freedom is $(L_x-2)\times (L_y-2)\times L_z \times L_{\tau}$~(see Fig.~\ref{fig:lattice}).
The temperatures $a^{-1}/L_{\tau}$ are $120.4\pm 0.3$ MeV, $120.8\pm 0.5$ MeV, and $120.3\pm 0.4$ MeV for the cases of $\beta=5.02$, $5.283$ and $5.35$, respectively.
One can see that, $a(L_x-2)$, $a(L_y-2)$, $aL_z$ and $a^{-1}/L_{\tau}$ of the lattices are nearly the same for the different parameter sets.
Therefore, approximately we are simulating on lattices with the same extents and temperatures but different lattice spacings.
The spatial extent of dynamical sites is about $(6.6\; {\rm fm})^2 \times 3.3\; {\rm fm}$.
In the following, we use $L_{\tau}=4$, $5$, and $6$ to denote the parameter sets and corresponding lattices.

\subsection{\label{sec:n.polyakovloop}Polyakov loop}

\begin{table}[htbp]
\begin{center}
\begin{tabular}{ccccccccc}
\hline
$\beta$ & $L_{\tau}$ & $T\;({\rm MeV})$ & $TU_{\rm th}$ & $TU_{\rm mes}$ & $K$ & $a\Omega_{\max}^I$ & $\Omega_c^I\;({\rm MeV})$ \\
\hline
$5.02$ & $4$  & $120.4\pm 0.3$ & $200$ & $3800$ & $10$ & $0.08775$ & $33.8\pm 4.2$\\
$5.283$ & $5$ & $120.8\pm 0.5$ & $200$ & $5800$ & $10$ & $0.0702$ & $16.9\pm 4.2$\\
$5.35$ & $6$  & $120.3\pm 0.4$ & $200$ & $5000$ & $10$ & $0.0585$ & $12.7\pm 4.2$\\
\hline
\end{tabular}
\end{center}
\caption{\label{tab:phasetransition1}The numbers of trajectories and the $\Omega_c^I$'s for each set of parameters.}
\end{table}
In order to study the effect of rotation, $TU_{\rm th}+(TU_{\rm th}+TU_{\rm mes})\times (K+1)$ trajectories are simulated sequentially with increasing $\Omega^I$.
For $\Omega^I=0$ we use $2TU_{\rm th}$ trajectories for thermalization and $TU_{\rm mes}$ configurations are measured.
Then we simulate $TU_{\rm th}+TU_{\rm mes}$ trajectories successively for each $\Omega_k^I=\Delta \Omega^I \times k$, where $k$ is an integer $0< k \leq K$.
The $\Delta \Omega^I$ is $\Delta \Omega^I = \Omega_{\max}^I / K$, where $\Omega_{\max}^I$ is approximately the maximally allowed angular velocity on the lattice.
$TU_{\rm th}$, $TU_{\rm mes}$, $K$, and $a\Omega_{\max}^I$ for each case are listed in Table~\ref{tab:phasetransition1}.
Taking $L_{\tau}=4$ as an example, $TU_{\rm th}+(TU_{\rm th}+TU_{\rm mes})\times (K+1)=200+(200+3800)\times 11$ trajectories are simulated.
The distance between the furthest dynamical site and the axis of rotation is $r_{\rm max}=\sqrt{2}((L_x/2)-1)a=8\sqrt{2}a$, with $a\Omega_{\max}^I=0.08775$, $\Omega_{\max}^I r_{\rm max}\approx 0.993< 1$ to preserve causality when analytically continued to real rotation.

To investigate the effect of the Dirichlet boundary condition, we use the radial distribution of the Polyakov loop over the ${\bf x}-{\bf y}$ plane denoted as $p(r)$ which is defined as,
\begin{equation}
\begin{split}
&p({\bf n})=\frac{1}{N_c}{\rm tr}\left[\prod _{n_{\tau} =0}^{L_{\tau} - 1}U_{\tau}\left(n)\right)\right],\\
&p(r)=\frac{1}{N_{S_r}}\sum _{{\bf n} \in S_r} p({\bf n}),\\
&S_r=\left\{{\bf n}|\; a\sqrt{n_x^2+n_y^2}=r\right\},\\
\end{split}
\label{eq.3.1}
\end{equation}
where $N_{S_r}$ is the number of spatial sites in the set $S_r$, and $N_c=3$ is the color number.

\begin{figure}[htbp]
\begin{center}
\includegraphics[width=0.48\hsize]{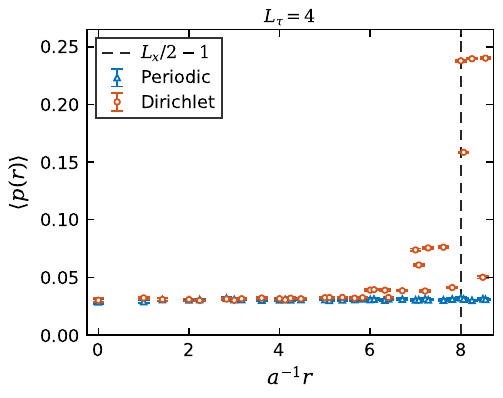}
\includegraphics[width=0.48\hsize]{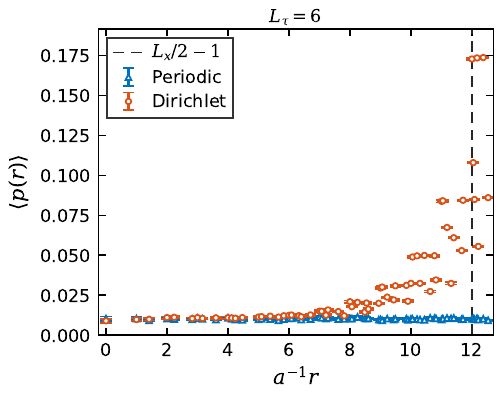}
\caption{\label{fig:boundary}$\langle p(r)\rangle$ with different boundary conditions, the left panel is for the case of $L_{\tau}=4$, the right panel is for $L_{\tau}=6$. 
Note that there are more points for periodic boundary condition because in the case of Dirichlet boundary condition, sites with some values of $r$ are not dynamical, thus those $\langle p(r)\rangle$ are not presented. The sites with $a^{-1}r$ smaller than the dashed line sit inside the inscribed cylinder.}
\end{center}
\end{figure}
As representations, we run the simulation on $L_{\tau}=4,6$ lattices with both Dirichlet boundary condition and periodic boundary condition at $\Omega^I=0$ and with parameters in Table~\ref{tab:phasetransition1}.
$\langle p(r)\rangle$ are measured and shown in Fig.~\ref{fig:boundary}. We find that $\langle p(r)\rangle$ is enlarged near the boundary, which might be consistent with the chiral restoration from Dirichlet boundary as pointed out in Ref.~\cite{Tiburzi:2013vza}. When $a^{-1}r<(L_x/2)-1$, the boundary effect is small, which can be attributed to the relatively small spatial thermal correlation lengths~\cite{Braguta:2023yjn}. To concentrate on the effect of rotation, we introduce an inscribed cylinder defined as the volume with $a^{-1}r<(L_x/2) -1$ as depicted in Fig.~\ref{fig:lattice}, and the following results are obtained within the inscribed cylinder.

The confinement-deconfinement phase transition is studied by measuring the Polyakov loop and the susceptibility of Polyakov loop inside the inscribed cylinder, which are defined as,
\begin{equation}
\begin{split}
&S_{ic}=\{{\bf n} | \sqrt{n_x^2+n_y^2}<\frac{L_x}{2}-1\},\\
&P=\frac{1}{V_{ic}}\sum _{{\bf n}\in S_{ic}} p({\bf n}),\\
&\chi _P=V_{ic}\left(\langle P^2 \rangle-\langle P\rangle ^2\right),
\end{split}
\label{eq.3.2}
\end{equation}
where $S_{ic}$ is the set of all spatial sites inside the inscribed cylinder shown in Fig.~\ref{fig:lattice}~(the sites on the edge are excluded), $V_{ic}$ is the number of spatial sites in the set $S_{ic}$, $p({\bf n})$ is defined in Eq.~(\ref{eq.3.1}).

\begin{figure}[htbp]
\begin{center}
\includegraphics[width=0.48\hsize]{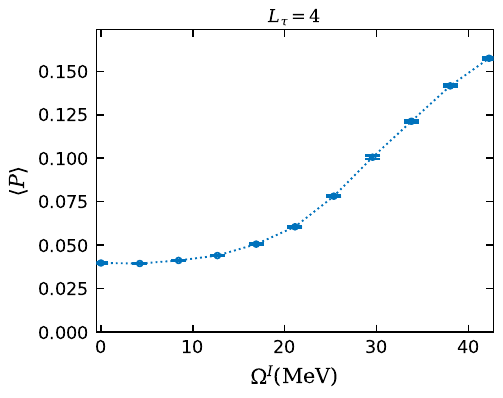}
\includegraphics[width=0.48\hsize]{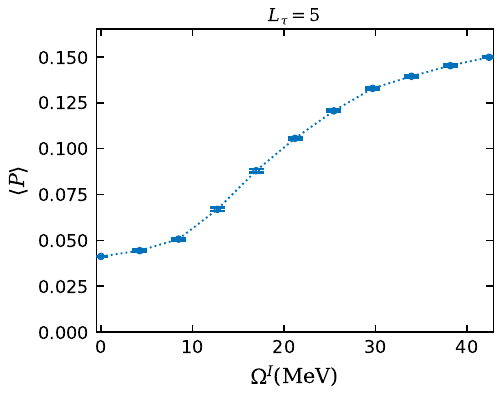}\\
\includegraphics[width=0.48\hsize]{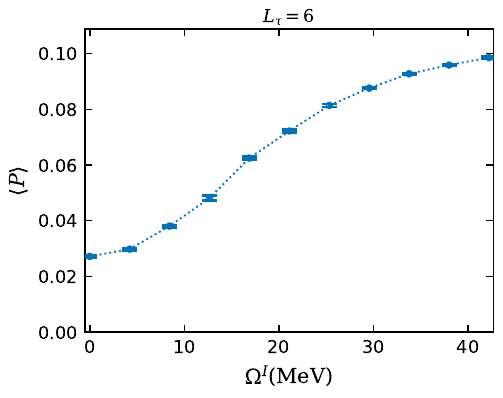}
\end{center}
\caption{\label{fig:polyakov}$\langle P\rangle$ as a function of $\Omega^I$ for different parameters.
The top left panel is for $L_{\tau}=4$, the top right panel is for $L_{\tau}=5$, and the bottom panel is for $L_{\tau}=6$. }
\end{figure}
Since the full-volume Polyakov loop contains the nonphysical enhancement near the Dirichlet boundary, we use $\langle P\rangle$ defined in Eq.~(\ref{eq.3.2}) to suppress this boundary effect.
The results of $\langle P\rangle $ are shown in Fig.~\ref{fig:polyakov}.
We find that $\langle P \rangle$ grows with $\Omega^I$, indicating that imaginary rotation will drive the system toward deconfinement.
This is inconsistent with the model predictions, but consistent with results in Refs.~\cite{Braguta:2020biu,Braguta:2021jgn,Yang:2023vsw}.

\begin{figure}[htbp]
\begin{center}
\includegraphics[width=0.48\hsize]{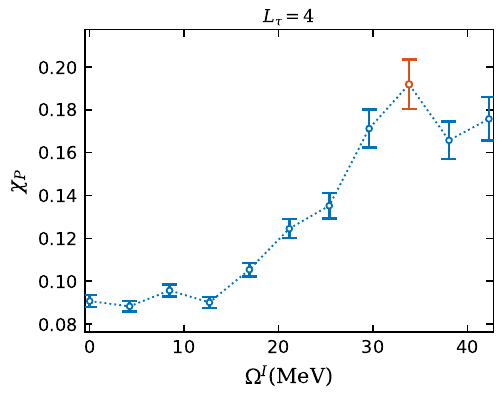}
\includegraphics[width=0.48\hsize]{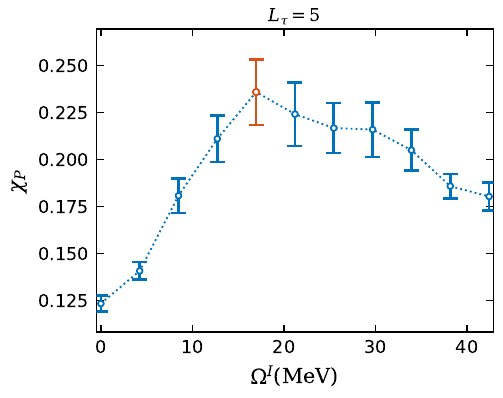}\\
\includegraphics[width=0.48\hsize]{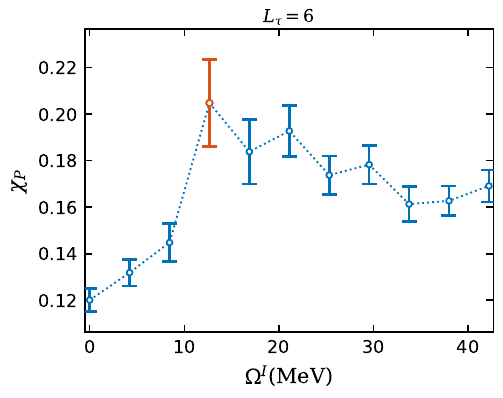}
\end{center}
\caption{\label{fig:polyakovsusceptibility}Same as Fig.~\ref{fig:polyakov} but for $\chi _P$.
The top left panel is for $L_{\tau}=4$, the top right panel is for $L_{\tau}=5$, and the bottom panel is for $L_{\tau}=6$.}
\end{figure}
The results of $\chi _P$ are shown in Fig.~\ref{fig:polyakovsusceptibility}.
The pseudo critical angular velocity of the transitions is denoted as $\Omega_c^I$, and the values of $\Omega_c^I$ are identified by the positions of the largest $\chi _P$, which are listed in Table~\ref{tab:phasetransition1} with systematic error $\Delta \Omega^I$.
Comparing the three parameter sets shown here, we find that $\Omega_c^I$ or $T_c$ decrease with lattice spacing, and become stable in the cases of $L_{\tau}=5$ and $6$.
The results for $L_{\tau}=5$ and $6$ agree within the systematic error, demonstrating that for the cases $L_{\tau}=5$ and $6$, lattice spacings are small enough to exhibit the effect of imaginary rotation.

\subsection{\label{sec:n.chiral}Chiral condensate}

The case of staggered fermion where chiral symmetry is respected was studied in Ref.~\cite{Yang:2023vsw}.
Although the Wilson-Dirac operator does not respect the chiral symmetry, the naively defined chiral condensate $\langle \bar{\psi} \psi \rangle $ can be measured~\cite{Bernard:1993en}, which can provide some insights to the change of chiral condensate with the imaginary rotation. The discretized version of the naively defined chiral condensate and its susceptibility inside the inscribed cylinder are,
\begin{equation}
\begin{split}
&\sigma = \frac{2a^{-3}\kappa }{V_{ic} L_{\tau}} \sum _{S_{ic},n_{\tau}}{\rm tr}_{c,s}\left[D^{-1}(n|n)\right],\\
&\chi _{\sigma} = a^4(V_{ic}L_{\tau})\left(\langle \sigma^2 \rangle-\langle \sigma\rangle ^2\right),\\
\end{split}
\label{eq.3.3}
\end{equation}
where $V_{ic}$, and $S_{ic}$ are defined in Eq.~(\ref{eq.3.2}), ${\rm tr}_{c,s}$ is the trace of color and spinor indices.

\begin{figure}[htbp]
\begin{center}
\includegraphics[width=0.48\hsize]{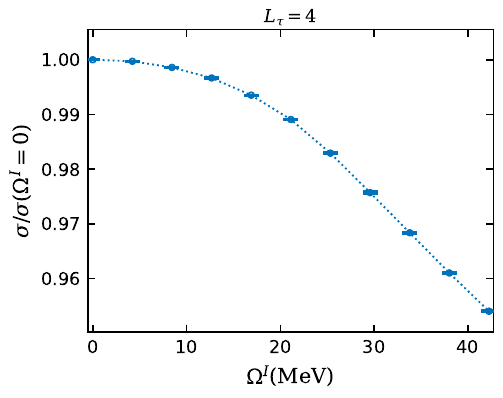}
\includegraphics[width=0.48\hsize]{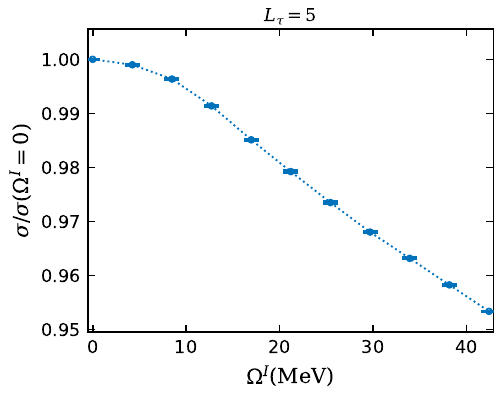}\\
\includegraphics[width=0.48\hsize]{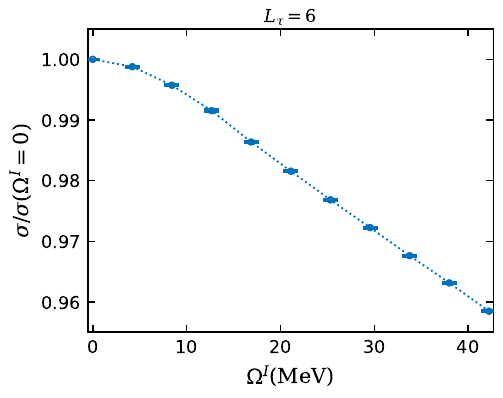}
\end{center}
\caption{\label{fig:chiral}Same as Fig.~\ref{fig:polyakov} but for $\sigma/\sigma(\Omega^I=0)$.
The top left panel is for $L_{\tau}=4$, the top right panel is for $L_{\tau}=5$, and the bottom panel is for $L_{\tau}=6$.}
\end{figure}
The results of $\sigma/\sigma(\Omega^I=0)$ are shown in Fig.~\ref{fig:chiral}.
It can be seen from Fig.~\ref{fig:chiral} that the inscribed-cylinder chiral condensate decreases with the growth of imaginary angular velocity, indicating the tendency of chiral symmetry restoration. This is consistent with results in Ref.~\cite{Yang:2023vsw}.

\begin{figure}[htbp]
\begin{center}
\includegraphics[width=0.48\hsize]{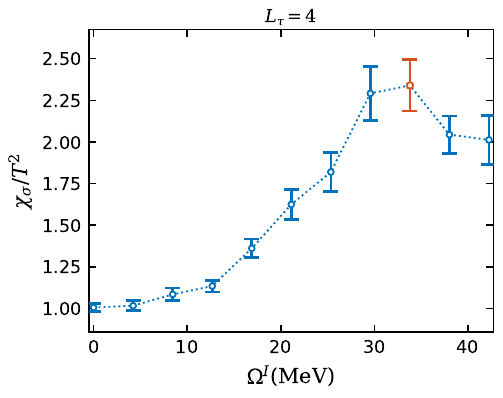}
\includegraphics[width=0.48\hsize]{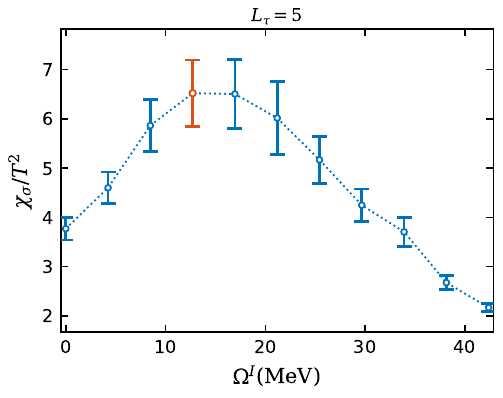}\\
\includegraphics[width=0.48\hsize]{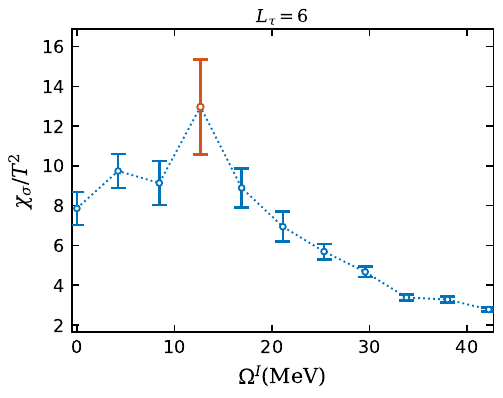}
\end{center}
\caption{\label{fig:chiralsusceptibility}Same as Fig.~\ref{fig:polyakov} but for $\chi _{\sigma}/T^2$.
The top left panel is for $L_{\tau}=4$, the top right panel is for $L_{\tau}=5$, and the bottom panel is for $L_{\tau}=6$.}
\end{figure}
The chiral susceptibility defined in Eq.~(\ref{eq.3.3}) is also measured, and shown in Fig.~\ref{fig:chiralsusceptibility}.
The positions of the peaks of the chiral susceptibility are consistent with Fig.~\ref{fig:polyakovsusceptibility} within the $\Delta \Omega^I$'s tolerance.
The result supports the observation that the confinement-deconfinement and chiral symmetry breaking transitions occur roughly simultaneously~\cite{Yang:2023vsw}.

\subsection{\label{sec:n.radialdistribution}Radial distribution}

In a rotating system, the translational invariance is broken in the transverse plane.
As a result, one can expect a non-trivial radial distribution of observables such as $\langle p(r)\rangle$.
As shown in the previous subsection, $\langle P\rangle$ depends on $\Omega^I$, so $\langle p(r)\rangle$ also depends on $\Omega^I$.
In the following we use $\langle p(r,\Omega^I)\rangle$ to denote $\langle p(r)\rangle$ at different $\Omega^I$.
Similarly, we can define the susceptibility as,
\begin{equation}
\begin{split}
&\chi_P(r,\Omega^I)=N_{S_r}\left(\langle p^2(r,\Omega^I)\rangle -\langle p(r,\Omega^I)\rangle ^2\right),
\end{split}
\label{eq.3.4}
\end{equation}
where $N_{S_r}$ is the number of spatial sites in $S_r$ defined in Eq.~(\ref{eq.3.1}).
In the case of chiral condensate, 
\begin{equation}
\begin{split}
&\sigma (r, \Omega^I) = \frac{2a^{-3}\kappa }{N_{S_r} L_{\tau}} \sum _{S_r,n_{\tau}}{\rm tr}_{c,s}\left[D^{-1}(n|n)\right],\\
&\chi _{\sigma}(r,\Omega^I)=a^4N_{S_r}L_{\tau}\left(\langle \sigma^2(r,\Omega^I)\rangle -\langle \sigma(r,\Omega^I)\rangle ^2\right),
\end{split}
\label{eq.3.5}
\end{equation}
where $\Omega^I$ in $\sigma (r, \Omega^I)$ means $\sigma (r, \Omega^I)$ is measured using configurations at fixed $\Omega^I$.
In this definition, we consider the region at radius $r$ as a thin cylindrical shell with finite volume.

\begin{figure}[htbp]
\includegraphics[width=0.48\hsize]{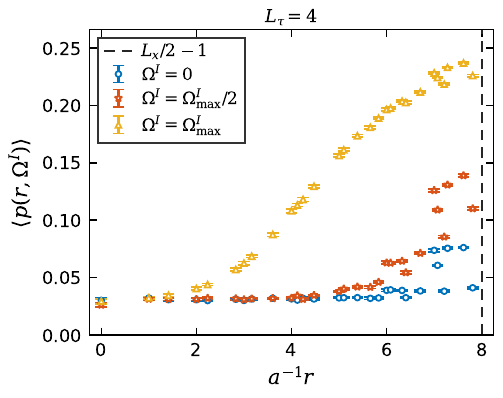}
\includegraphics[width=0.48\hsize]{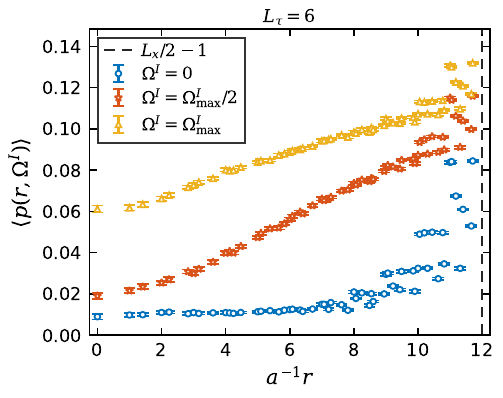}
\caption{\label{fig:polyakovdist}$\langle p(r)\rangle$ at different $\Omega^I$~($\langle p(r,\Omega^I)\rangle$) for the cases of $L_{\tau}=4$~(the left panel) and $L_{\tau}=6$~(the right panel). 
The points with $\Omega^I=0$ are the same as the points with Dirichlet boundary condition in Fig.~\ref{fig:boundary}.}
\end{figure}
Taking the cases of $L_{\tau}=4$ and $6$ as examples, $\langle p(r,\Omega^I)\rangle$ are shown in Fig.~\ref{fig:polyakovdist}.
We find that the Polyakov loop at the sites further from the rotating axis is more strongly affected by rotation, implying that the effect of rotation might be governed by the linear velocity $r\Omega^I$ or the centrifugal force $(\Omega^I)^2r$. After comparing $\langle p(r,\Omega_k^I)\rangle$ with respect to $r\Omega_k^I$, $r^2\Omega_k^I$, and $r(\Omega_k^I)^2$, we find that $\langle p(r,\Omega_k^I)\rangle$ fits best if viewed as a function of $v^I=r\Omega_k^I$ for $v^I$ up to 0.6.

\begin{figure}[htbp]
\begin{center}
\includegraphics[width=0.92\hsize]{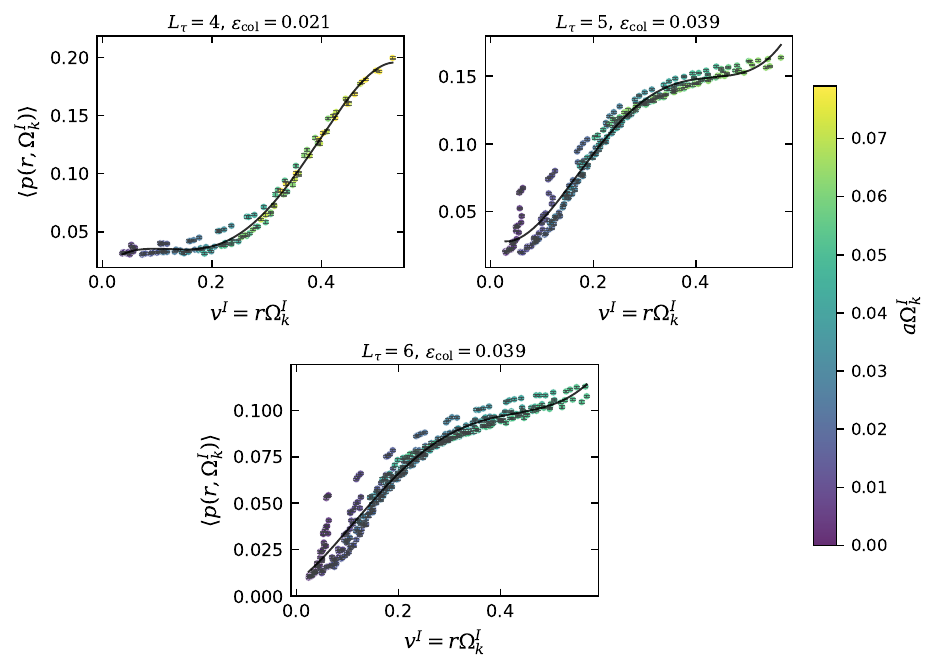}
\end{center}
\caption{\label{fig:polyakovro}$\langle p(r,\Omega_k^I)\rangle$ as a function of the local velocity $v^I=r\Omega_k^I$ in the window $4<a^{-1}r<L_x/2-2$ and $\Omega_k^I=\Delta \Omega^I\times k$ with $1\leq k\leq K-1$.
The top left panel is for $L_{\tau}=4$, the top right panel is for $L_{\tau}=5$, and the bottom panel is for $L_{\tau}=6$. 
The color denotes $a\Omega_k^I$, and the black line is a guide to the eye obtained from a fourth-order polynomial fit to the points shown in each panel, which is not used as a physical fit function.}
\end{figure}
The cases of $p(r,\Omega_k^I)$ as functions of $v^I=r\Omega_k^I$ are shown in Fig.~\ref{fig:polyakovro}.
To quantify how $p(r,\Omega_k^I)$ for different values of $r$ and $\Omega_k^I$ collapses into a `single' band as shown in Fig.~\ref{fig:polyakovro}, we scan the radial and angular-velocity windows and define a dimensionless score from the spread of $\langle p\rangle$ among points with similar $v^I$.
The radius and angular velocity are treated as independent indices, i.e., for each radial shell $r_{\alpha}$ and each simulated angular velocity $\Omega_k^I=\Delta \Omega^I\times k$, we define $v^I_{\alpha k}=r_{\alpha}\Omega_k^I$ and $q_{\alpha k}=\langle p(r_{\alpha},\Omega_k^I)\rangle$.
We divide the $v^I_{\alpha k}$ axis into 12 equal bins ${\cal B}_b$ in each candidate window, with bin width $\Delta v^I=(v^I_{\max}-v^I_{\min})/12$.
For the selected window used below, $\Delta v^I=0.041$, $0.045$, and $0.045$ for $L_{\tau}=4$, $5$, and $6$, respectively.
For each bin we define $\eta_b={\rm median}_{(\alpha,k)\in{\cal B}_b}|q_{\alpha k}-{\rm median}_{(\beta,l)\in{\cal B}_b}(q_{\beta l})|$, which is the median absolute deviation from the bin median and can be used as a robust measure of the vertical scatter among points with similar $v^I$.
The collapse score is $\epsilon_{\rm col}=\left[(\sum_b |{\cal B}_b|\eta_b)/(\sum_b |{\cal B}_b|)\right]/(p_{95}-p_5)$, where $|{\cal B}_b|$ is the number of points in ${\cal B}_b$, $p_{95}-p_5$ is the 5--95 percentile range of $q_{\alpha k}$ in the same candidate window.
This percentile range is a custom robust vertical scale used only to make $\epsilon_{\rm col}$ dimensionless and less sensitive to a few outlying points than a max--min range.
The window $4<a^{-1}r<L_x/2-2$ and $\Omega_k^I=\Delta \Omega^I\times k$ with $1\leq k\leq K-1$ gives $\epsilon_{\rm col}=0.021$, $0.039$, and $0.039$ for $L_{\tau}=4$, $5$, and $6$, respectively.
The $k=0$ data are not used in this test because all radii are mapped to $v^I=0$, while the largest angular velocity, $k=K$, is excluded because the system has already entered the deconfined region, where the influence of neighboring sites can propagate while $v^I$ is a purely local quantity.
The result $\epsilon_{\rm col}\simeq 0.04$ means that the median absolute scatter at fixed $v^I$ is about $4\%$ of this robust vertical variation of $\langle p\rangle$ in that window.~\footnote{Changing the vertical normalization from the 5--95 percentile range to the 2.5--97.5 percentile range gives $\epsilon_{\rm col}=0.019$, $0.037$, and $0.037$ for $L_{\tau}=4$, $5$, and $6$, respectively, while using the 10--90 percentile range gives $0.025$, $0.042$, and $0.044$. Therefore $\epsilon_{\rm col}\simeq 0.04$ is used only as an empirical diagnostic of the visual collapse, not as a physical threshold.}
This collapse indicates that, within the selected window, the Polyakov loop is approximately controlled by the local velocity $v^I$.

\begin{figure}[htbp]
\begin{center}
\includegraphics[width=0.92\hsize]{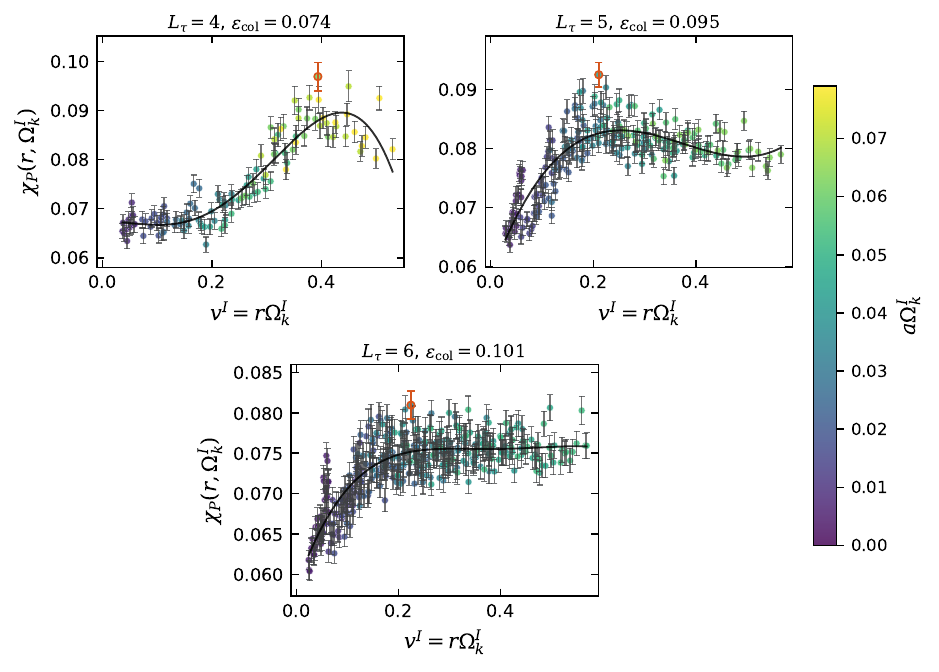}
\end{center}
\caption{\label{fig:polyakovchiro}$\chi_P(r,\Omega_k^I)$ as a function of the local velocity $v^I=r\Omega_k^I$ in the same window as Fig.~\ref{fig:polyakovro}.}
\end{figure}

Since Polyakov loop is approximately a function of $v^I$, the phase transition inferred by the Polyakov loop should also be related to $v^I$.
To verify, $\chi_P(r,\Omega_k^I)$ as functions of $v^I=r\Omega_k^I$ are shown in Fig.~\ref{fig:polyakovchiro}.
It can be observed that, despite the larger statistical errors compared with $\langle p(r,\Omega_k^I)\rangle$, a dominant curve can still be discerned in Fig.~\ref{fig:polyakovchiro}.
Furthermore, when $L_{\tau}=4,5$ and $6$, the presence of peaks can be observed on the curve. 
These peaks correspond to the pseudo-phase transition critical linear velocity~(denoted as $v_c^I$). 
From another perspective, it can be seen that when the phase transition occurs, different positions in the entire space are in different phases. 
As the imaginary angular velocity increases, deconfinement begins at the outer periphery of the system and progresses towards the center.
Similar mixed inhomogeneous phase in vortical gluon plasma is also observed in Refs.~\cite{Chernodub:2022veq,Braguta:2023iyx,Braguta:2024zpi}.

\begin{figure}[htbp]
\begin{center}
\includegraphics[width=0.92\hsize]{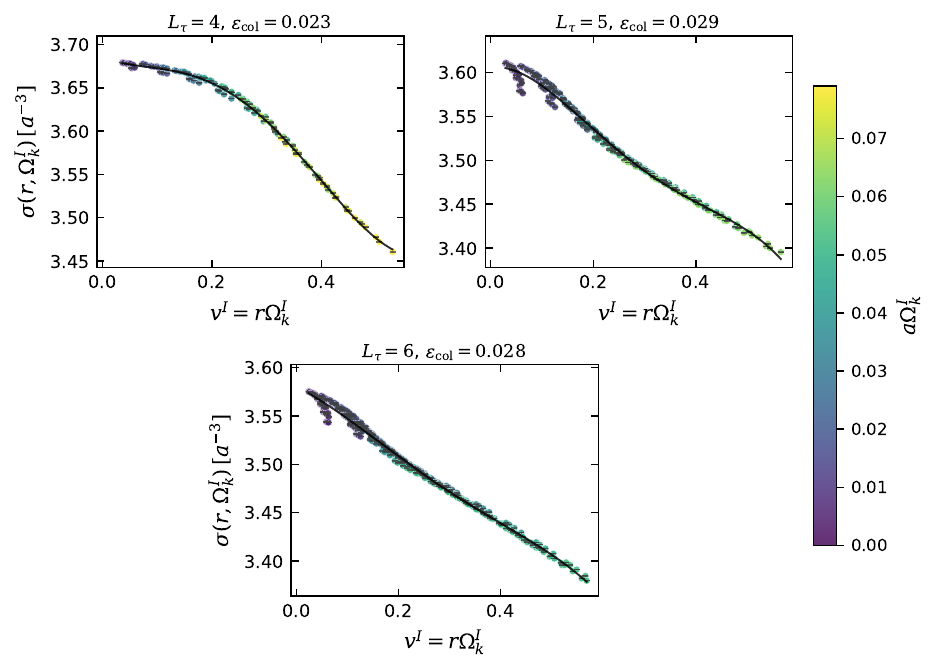}
\end{center}
\caption{\label{fig:chiralro}$\sigma(r,\Omega_k^I)$ as a function of the local velocity $v^I=r\Omega_k^I$ in the same window as Fig.~\ref{fig:polyakovro}.}
\end{figure}

\begin{figure}[htbp]
\begin{center}
\includegraphics[width=0.92\hsize]{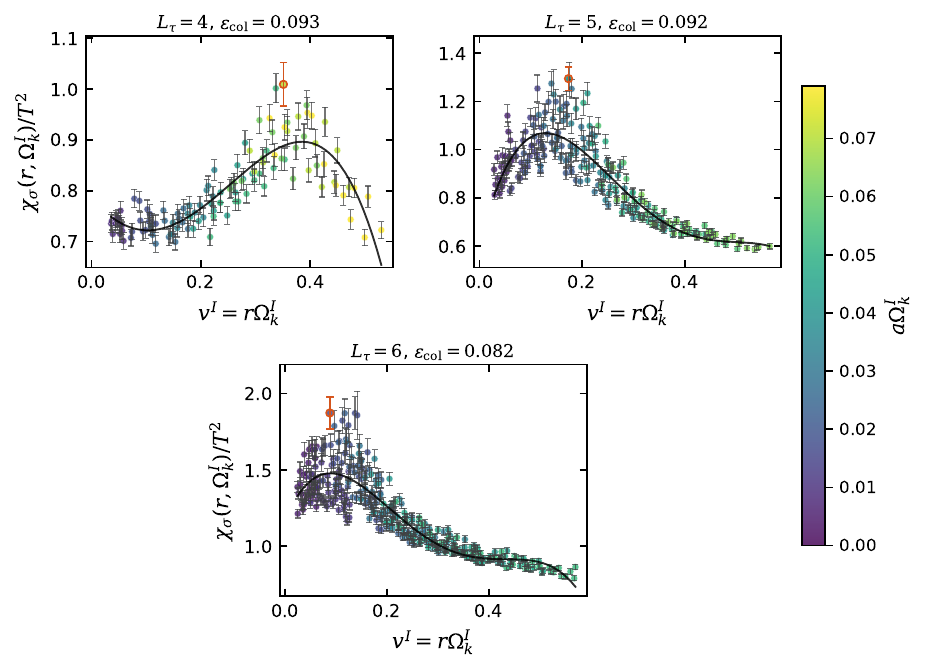}
\end{center}
\caption{\label{fig:chiralchiro}$\chi_{\sigma}(r,\Omega_k^I)/T^2$ as a function of the local velocity $v^I=r\Omega_k^I$ in the same window as Fig.~\ref{fig:polyakovro}.}
\end{figure}

In anticipation, a comparable phenomenon can be observed for the chiral condensate. 
The results for $\sigma(r,\Omega_k^I)$ and $\chi_{\sigma}(r,\Omega_k^I)/T^2$ are presented in Figs.~\ref{fig:chiralro} and \ref{fig:chiralchiro}.
Within the same selected window, $\sigma(r,\Omega_k^I)$ shows a clear collapse into a function of $v^I$, while $\chi_{\sigma}(r,\Omega_k^I)/T^2$ shows the same tendency with larger statistical fluctuations. The values of $v_c^I$ when $L_{\tau}=4,5$ and $6$ are consistent with the cases of Polyakov loop.

The observation that the order parameters scale as functions of the linear velocity (for the values of $v^I\leq 0.6$) is notable. Since $(v^I)^2$ is proportional to the centrifugal potential $-(\Omega^I)^2 r^2$ in the rotating frame, this scaling suggests that the phase transition is governed by the local value of this potential. But it needs further numerical studies to check whether the same scaling trend extends to larger values of $v^I$.

\section{\label{sec:angular}Angular momentum}

The angular momentum of QCD matter has attracted considerable attention, motivated in part by the ``nucleon spin puzzle''~\cite{Deur:2018roz,Ji:2020ena} and by spin-polarization phenomena in heavy-ion  collisions~\cite{Becattini:2024uha,Niida:2024ntm}. The rotating quark-gluon matter also provides an important scenario to study the angular momentum~\cite{Yamamoto:2013zwa,Yang:2023vsw} and moment of inertia~\cite{Braguta:2023yjn} of QCD matter.
Recent SU(3) Yang--Mills simulations have also studied the free energy, specific moment of inertia, and deformation of rotating gluon matter over a broad temperature range~\cite{Braguta:2025yud}.

There are various ways to decompose the angular momentum into different components in a gauge invariant way, among which, we consider Ji decomposition~\cite{Ji:1996ek}, Chen decomposition~\cite{Chen:2008ag} and Wakamatsu decomposition~\cite{Wakamatsu:2014zza}. They are,
\begin{equation}
\begin{split}
&{\bf J}_{Ji}={\bf J}_G+\sum _{N_f}\left({\bf L}_q + {\bf s}_q\right),\\
&{\bf J}_{Chen}={\bf L}_{G,chen}+{\bf s}_G+\sum _{N_f}\left({\bf L}_{q,chen} + {\bf s}_q\right),\\
&{\bf J}_{Wak}={\bf L}_{G,wak}+{\bf s}_G+\sum _{N_f}\left({\bf L}_q + {\bf s}_q\right),\\
\end{split}
\label{eq.4.1}
\end{equation}
with ${\bf L}_{G,wak}={\bf L}_{G,chen}+{\bf L}_{G,pot}$, ${\bf L}_{q,chen}= {\bf L}_q+{\bf L}_{q,pot}$, and the angular momenta investigated in this work are,
\begin{equation}
\begin{split}
&{\bf J}_G= \sum _a\int d^3x {\bf r} \times \left( {\bf E}^a \times {\bf B}^a\right),\\
&{\bf s}_q= \int d^3x \psi ^{\dagger}\frac{1}{2} {\bf \Sigma} \psi, \\
&{\bf L}_q= -i\int d^3x \psi ^{\dagger}{\bf r} \times {\bf D} \psi, \\
&{\bf s}_G= \sum _a\int d^3x {\bf E}^a  \times {\bf A}_{phys}^a, \\
\end{split}
\label{eq.4.2}
\end{equation}
where ${\bf A}_{pure}+{\bf A}_{phys}={\bf A}$ is non-Abelian generalized transverse-longitudinal decomposition of the vector potential ${\bf A}$, ${\bf D}_i=\partial _i + ig_{YM}{\bf A}_i$.
We use the convention $E_i=-F_{ti}$ and $B_k=\frac{1}{2}\epsilon_{ijk}F_{ij}$, thus $(B_x,B_y,B_z)=(F_{yz},F_{zx},F_{xy})$.

At nonzero imaginary angular velocity the color electric field entering the canonical gauge momentum is
\begin{equation}
\begin{split}
&E_{\Omega,i}^I=-F_{4i}-\Omega_I C_i,\\
&C_x=xF_{12},\qquad C_y=yF_{12},\qquad C_z=xF_{zy}-yF_{zx}.
\end{split}
\label{eq.4.2a}
\end{equation}
For imaginary angular velocity, the measured quantities are the imaginary parts of the $z$-components, $J^I=-i{\bf J}^z$. At finite $\Omega_I$, every gauge-field observable is reconstructed as $J^I(\Omega_I)=J^{I,0}+a\Omega_IJ^{I,\Omega}$, where $J^{I,\Omega}$ is obtained by replacing $E_i^I$ by $-C_i/a$ in the corresponding gauge-field contraction.
In the continuum limit the fermionic angular momenta do not depend explicitly on $\Omega_I$. 
After discretization, however, $s_q^I$ acquires an explicit $\Omega_I$ dependence through the exponential temporal spin factors of the action in Eq.~(\ref{eq.2.6}), while the other fermionic angular momenta remain independent of $\Omega_I$ explicitly. 
We therefore use the total $J^I$ for the fermionic angular momentum rather than the decomposed $J^{I,0}$ and $J^{I,\Omega}$.
The discretizations used for angular momenta are the same as those used for the action,
\begin{equation}
\begin{split}
&J_G^{I,0}(n)=-a^{-3}\frac{\beta}{N_c}\left(n_x {\rm Re}\,{\rm Tr}[V_{412}+V_{432}]-n_y{\rm Re}\,{\rm Tr}[V_{421}+V_{431}]\right),\\
&J_G^{I,\Omega}(n)=\frac{2\beta}{a^3N_c}\biggl\{n_x^2{\rm Re}\,{\rm Tr}[1-\bar{U}_{23}(n)]+n_y^2{\rm Re}\,{\rm Tr}[1-\bar{U}_{13}(n)]\\
&\hspace{35mm}+(n_x^2+n_y^2){\rm Re}\,{\rm Tr}[1-\bar{U}_{12}(n)]-n_xn_y{\rm Re}\,{\rm Tr}[V_{132}(n)]\biggr\},\\
&L_q^I(n)=-\kappa \bar{\psi}(n)\left\{\gamma _4 \left[x\left(U_y(n)\psi (n+y)-U_{-y}(n)\psi (n-y)\right)\right.\right.\\
&\left.\left.-y\left(U_x(n)\psi(n+x)-U_{-x}(n)\psi(n-x)\right)\right]\right\},\\
&s_q^{I}(n)=-\frac{ia\kappa}{2}\bar{\psi}(n)\biggl[\sigma ^E_{12}e^{\frac{i}{2}a\Omega^I\sigma ^E_{12}}(1-\gamma _4)U_{\tau}(n)\psi(n+\tau)\\
&-\sigma ^E_{12}e^{-\frac{i}{2}a\Omega^I\sigma ^E_{12}}(1+\gamma _4)U_{-\tau}(n)\psi(n-\tau)\biggr].\\
\end{split}
\label{eq.4.3}
\end{equation}
where, $C_i$'s are descretized as,
\begin{equation}
\begin{split}
&\hat C_x(n)=n_x\{\bar U_{12}(n)\}_{TA},\qquad
\hat C_y(n)=n_y\{\bar U_{12}(n)\}_{TA},\\
&\hat C_z(n)=n_x\{\bar U_{zy}(n)\}_{TA}-n_y\{\bar U_{zx}(n)\}_{TA},
\end{split}
\label{eq.4.2c}
\end{equation}
with $\bar{U}_{\mu\nu}$ defined in Eq.~(\ref{eq.2.3}), and subscript `TA' defined for a matrix $M$ as,
\begin{equation}
\begin{split}
&\{M\}_{TA}\equiv \frac{1}{2}\left(M-M^{\dagger}-\frac{1}{3}{\rm tr}(M-M^{\dagger})\right).\\
\end{split}
\label{eq.4.6}
\end{equation}
One can verify that,
\begin{equation}
\begin{split}
&a^4\sum _nJ_G^{I,0}(n)=\left.\frac{\partial S_G}{\partial \Omega^I}\right|_{\Omega^I =0},\;
 a^4\sum _{N_f}\sum _n\left(L_q^I(n)+s_q^I(n)\right)=\frac{\partial S_F}{\partial \Omega^I},\;
 a^4\sum _nJ_G^I(n)=\frac{\partial S_G}{\partial \Omega^I}.\\
\end{split}
\label{eq.4.4}
\end{equation}

To calculate $s_G^I(n)$, one needs to know the decomposition ${\bf A}_{pure}$ and ${\bf A}_{phys}$.
This can be done by gauge fixing, because in Coulomb gauge ${\bf A}_{pure}=0$ and ${\bf A}_{phys}={\bf A}$~\cite{Leader:2013jra}.
The decomposition of angular momentum we used is gauge invariant, the result does not depend on the gauge in which the angular momentum is measured.
Therefore, the result can be measured in Coulomb gauge.

With gauge invariant concerned, by ignoring high order contributions of $\mathcal{O}(a)$, with $\hat{A}=iaA$ the discretized $s_G^I$ is defined as,
\begin{equation}
\begin{split}
&s_G^{I,0}(n)=-a^{-3}\frac{\beta}{N_c}{\rm tr}\Bigl[\{U_{42}(n)\}_{TA}\hat{A}_{phys,x}-\{U_{41}(n)\}_{TA}\hat{A}_{phys,y}\Bigr],\\
&s_G^{I,\Omega}(n)=-a^{-3}\frac{\beta}{N_c}{\rm tr}\left[n_y\{\bar{U}_{12}(n)\}_{TA}\hat{A}_{phys,x}(n)-n_x\{\bar{U}_{12}(n)\}_{TA}\hat{A}_{phys,y}(n)\right].\\
\end{split}
\label{eq.4.5}
\end{equation}

By using $a^2F_{\mu\nu}=-i\left\{U_{\mu\nu}\right\}_{TA} + \mathcal{O}(a^{3})$, one can verify that the discretization reduces to the original definition in the continuous limit, and note that $U_{\mu\nu}(n)$ and $\hat A_{phys,\mu}(n)$ gauge transform covariantly, therefore, after the trace, the discretized versions are gauge invariant.

There are different definitions of ${\bf A}$ on the lattice which reduce to the same ${\bf A}$ in the continuum limit. We compare the results obtained with the linear definition $A_{\mu}(n)=\left\{U_{\mu}(n)\right\}_{TA}/ia$~\cite{Rothe:1992nt} and the logarithmic definition $A_{\mu}(n)=\log (U_{\mu}(n))/ia$~\cite{Ilgenfritz:2010gu,Rothe:1992nt}. For linear definition, we use overrelaxation Los Alamos gauge fixing method~\cite{Cucchieri:1996jm,Paciello:1991bd}, while for logarithmic definition we use Cornell method~\cite{Davies:1987vs}.
We have verified that the difference between linear definition and logarithmic definition is negligible for all results when $L_{\tau}=4$, therefore in the following, only the results with linear definition are presented.

The angular momenta with respect to the gauge field can be measured directly using definitions in Eqs.~(\ref{eq.4.3}) and (\ref{eq.4.5}). 
As a summary, angular momenta with respect to the fermion field are,
\begin{equation}
\begin{split}
&L_q^I(n)=a^{-3}\kappa {\rm tr}_{c,s}\left\{\gamma _4\left[n_x \left(U_y\delta _{n+y,m} - U_{-y}\delta _{n-y,m}\right)\right.\right. \\
&\left.\left.- n_y \left(U_{x}\delta _{n+x,m} - U_{-x}\delta _{n-x,m}\right)\right] D^{-1}(m|n)\right\},\\
&s_q^{I}(n)=\frac{i}{2}a^{-3}\kappa {\rm tr}_{c,s}\biggl[\left(\sigma _{12}^E e^{\frac{i}{2}a\Omega^I\sigma ^E_{12}}(1-\gamma _4)U_{\tau}(n)\delta_{n+\tau,m}\right.\\
&\left.-\sigma _{12}^E e^{-\frac{i}{2}a\Omega^I\sigma ^E_{12}}(1+\gamma _4)U_{-\tau}(n)\delta_{n-\tau,m}\right)D^{-1}(m|n)\biggr].\\
\end{split}
\label{eq.4.7}
\end{equation}

Since the angular momenta are also affected by the boundary condition, in the following we only consider the region inside the inscribed cylinder.
Similar as the previous sections, we define the averaged angular momentum $J$ as,
\begin{equation}
\begin{split}
&J^I=\frac{1}{V_{ic}L_{\tau}}\sum _{S_{ic},n_{\tau}}J^I(n),\\
\end{split}
\label{eq.4.9}
\end{equation}
where $V_{ic}$ and $S_{ic}$ are defined in Eq.~(\ref{eq.3.2}).

\begin{figure}[htbp]
\centering
\includegraphics[width=0.98\textwidth]{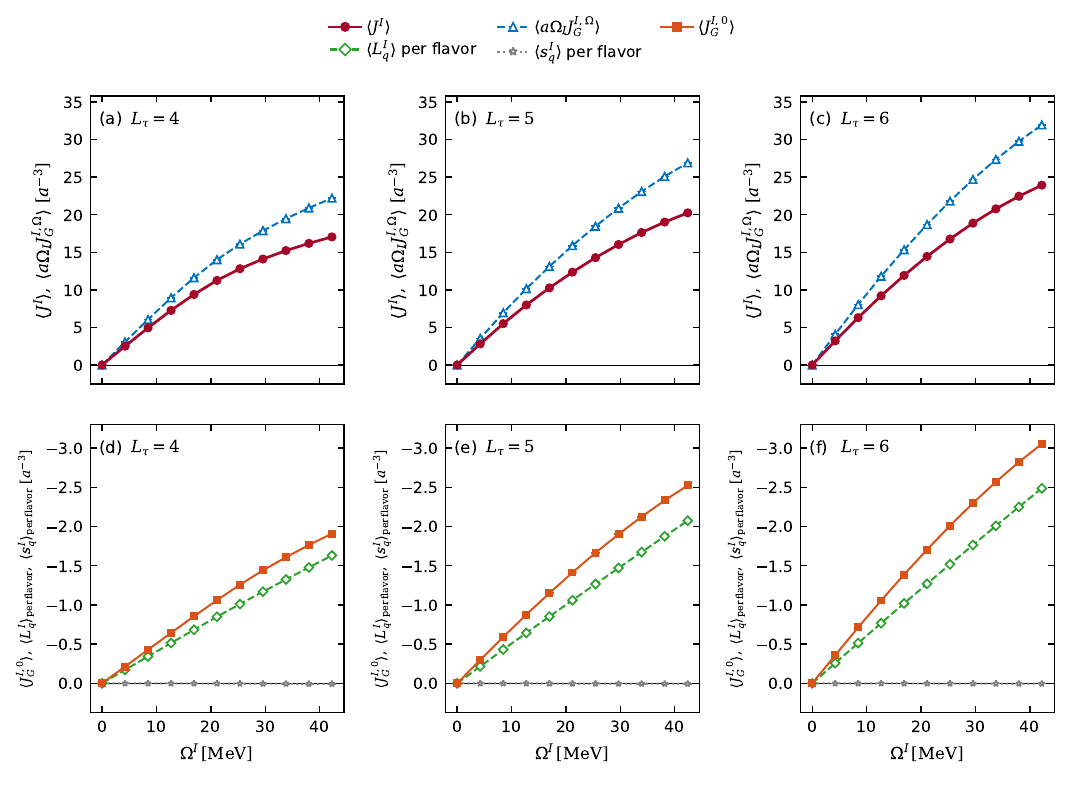}
\caption{\label{fig:totalJ}$J^I(\Omega_I)=J_G^{I,0}+a\Omega_IJ_G^{I,\Omega}+N_f(L_q^I+s_q^I)$ inside the inscribed cylinder for $L_{\tau}=4$, $5$, and $6$. 
The upper row shows $\langle J^I\rangle$ together with the dominant explicit-rotation gauge contribution $\langle a\Omega_IJ_G^{I,\Omega}\rangle$. 
The lower row shows $\langle J_G^{I,0}\rangle$, $\langle L_q^I\rangle$, and the full finite-$\Omega_I$ fermion spin $\langle s_q^I\rangle$.
At nonzero imaginary angular velocity, $\langle J_G^{I,0}\rangle$ and $\langle L_q^I\rangle$ are negative, while $\langle s_q^I\rangle$ is positive and much smaller.
Statistical errors are $\sqrt{2\tau_{\rm int}}\sigma_{\rm st}$ and are smaller than the marker size in all panels.}
\end{figure}
$\langle J^I\rangle$, $\langle a\Omega_I J_G^{I,\Omega}\rangle$, $\langle J_G^{I,0}\rangle$, $\langle L_q^I\rangle$, and $\langle s_q^I\rangle$ are shown in Fig.~\ref{fig:totalJ}.
It can be seen that, the total angular momentum is dominated by $\langle a\Omega_I J_G^{I,\Omega}\rangle$.
Except for $\langle a\Omega_I J_G^{I,\Omega}\rangle$ and $\langle s_q^I\rangle$, the other components, $\langle J_G^{I,0}\rangle$ and $\langle L_q^I\rangle$, are negative which is consistent with the results in Ref.~\cite{Yamamoto:2013zwa,Yang:2023vsw}.
For $\langle s_q^I\rangle$, the definition is different from Ref.~\cite{Yamamoto:2013zwa} which sets $\Omega _I$ to zero in the temporal spin factor.

\begin{figure*}[htbp]
\centering
\includegraphics[width=0.98\textwidth]{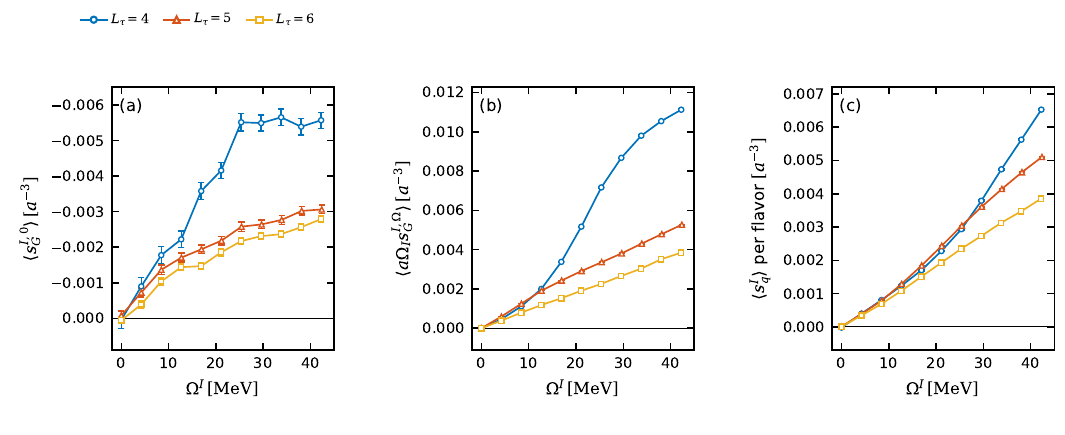}
\caption{\label{fig:lic}
Same as Fig.~\ref{fig:totalJ} but for $\langle s_G^{I,0}\rangle$~(panel (a)), $\langle a\Omega_Is_G^{I,\Omega}\rangle$~(panel (b)), and $\langle s_q^I\rangle$~(panel (c)).
The fermion spin $\langle s_q^I\rangle$ is shown again because it cannot be read clearly in Fig.~\ref{fig:totalJ}.}
\end{figure*}
$\langle s_G^{I,0}\rangle$, $\langle a\Omega_I s_G^{I,\Omega}\rangle$, and $\langle s_q^I\rangle$ are shown in Fig.~\ref{fig:lic}.
For $\langle s_G^{I,0}\rangle$ and $\langle a\Omega_I s_G^{I,\Omega}\rangle$, it can be seen that $\langle s_G^{I,0}\rangle < 0$ and $\langle a\Omega_I s_G^{I,\Omega}\rangle > 0$ which is consistent with the behavior of $J_G^I$, and $|\langle s_G \rangle|$ grows with $\Omega^I$.
In Appendix~\ref{sec:n.decomposition}, we present the results for different decompositions of the the angular momentum according to Eq.~(\ref{eq.4.1}).

In the present work we keep the angular-momentum related observables unrenormalized without subtracting the vacuum contribution. 
This is different from Refs.~\cite{Braguta:2023yjn,Braguta:2023tqz} which instead subtracts the zero-temperature moment of inertia to isolate the thermal contribution. 
By keeping the zero-temperature contributions, we could track possible non-trivial QCD vacuum contribution to the moment of inertia. 
In fact, an interacting quantum vacuum may itself have a nonzero rotational response~\cite{Flachi:2022hfj,Chen:2026ced}. 
In particular, Ref.~\cite{Mameda:2023sst} discusses a rotational correction to the QCD vacuum energy, dominated by the gluon condensate, and the associated moment of inertia. 
Therefore, whether this vacuum contribution should be removed from the physical QCD moment of inertia remains unsettled. 
As a consistency check, we also computed the quench-approximation analogue of Ref.~\cite{Braguta:2023yjn}, which is presented in Appendix~\ref{sec.ap.4}.

\subsection{\label{sec:n.momentaradial}Radial distributions of angular momenta and the angular momenta in the inscribed cylinder}

Given that different regions in the system may be in different phases, it is necessary to first investigate the radial distribution of angular momentum. 
The measured quantities are,
\begin{equation}
\begin{split}
&J^I(r)=\frac{1}{N_{S_r}L_{\tau}}\sum _{S_r,n_{\tau}}J^I(n),\\
\end{split}
\label{eq.4.8}
\end{equation}
where $J^I$ can be $J_G^I$, $s_G^I$, $L_q^I$, and $s_q^I$, $S_r$ and $N_{S_r}$ are defined in Eq.~(\ref{eq.3.1}).

\begin{figure}[htbp]
\begin{center}
\includegraphics[width=0.92\hsize]{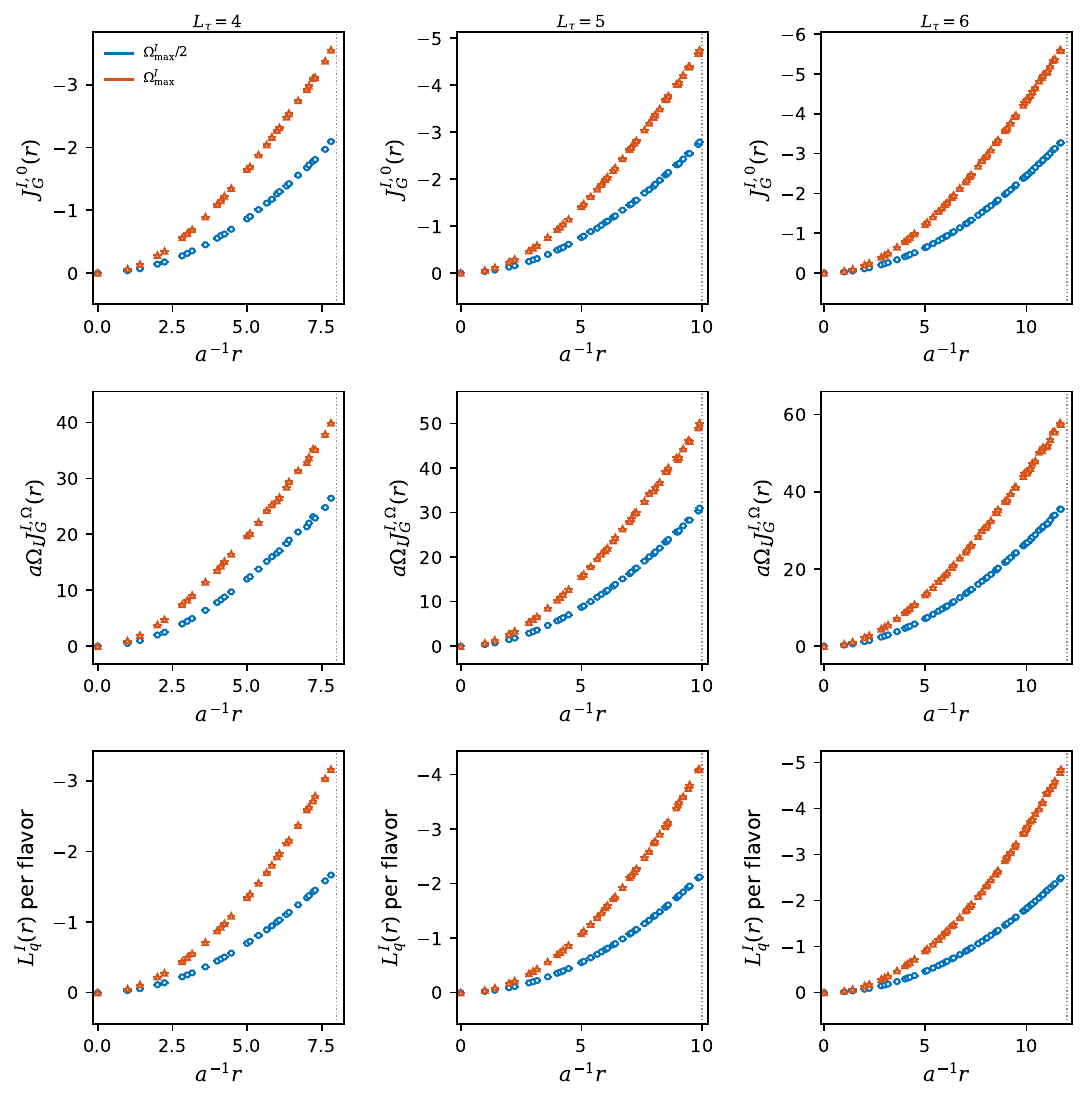}
\end{center}
\caption{\label{fig:jgr}Radial profiles at $\Omega_k^I=\Omega_{\max}^I/2$ and $\Omega_{\max}^I$ for $a^{-1}r<L_x/2-1$. The first row shows $J_G^{I,0}(r)$, the second row shows $a\Omega_IJ_G^{I,\Omega}(r)$, and the third row shows $L_q^I(r)$. 
Columns correspond to $L_{\tau}=4$, $5$, and $6$.}
\end{figure}
$J_G^{I,0}(r)$, $a\Omega_IJ_G^{I,\Omega}(r)$ and $L_q^I(r)$ at different $\Omega^I$ are shown in Fig.~\ref{fig:jgr}.
Inside the inscribed cylinder, $J_G^{I,0}(r)$, $J_G^I(r)$ and $L_q^I(r)$ are approximately parabolas.

\begin{figure}[htbp]
\begin{center}
\includegraphics[width=0.92\hsize]{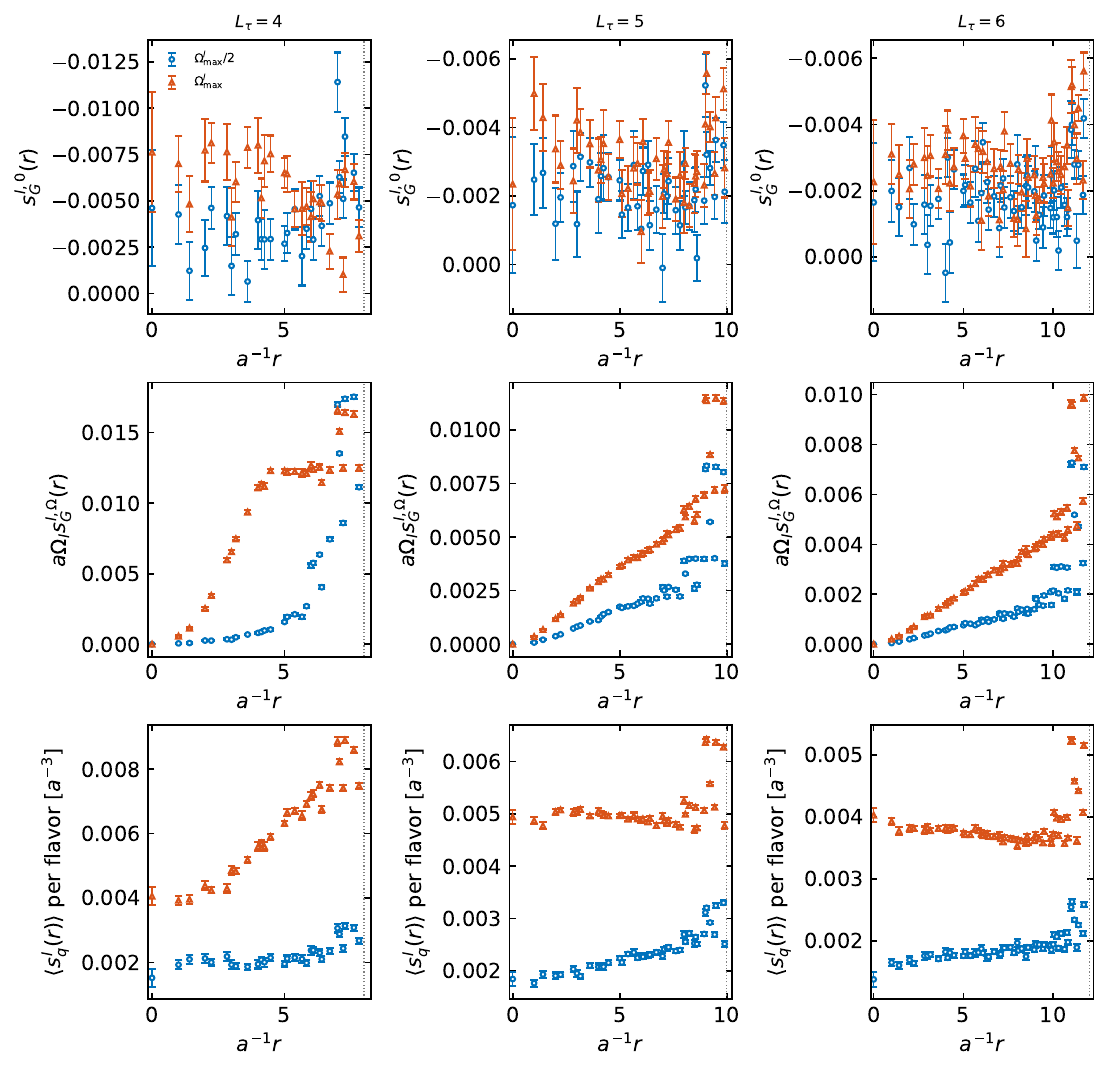}
\end{center}
\caption{\label{fig:sgr}\label{fig:sqr}Same as Fig.~\ref{fig:jgr} but for $s_G^{I,0}(r)$~(first row), $a\Omega_Is_G^{I,\Omega}(r)$~(second row), and the fermion spin $\langle s_q^I(r)\rangle$~(third row).}
\end{figure}

The spin angular momentum is non-zero due to polarization effect.
$s_G^{I,0}(r)$, $a\Omega_Is_G^{I,\Omega}(r)$ and $s_q^I(r)$ at different $\Omega^I$ are shown in Fig.~\ref{fig:sgr}.
Both $s_G^I$ and $s_q^I$ are found to be much smaller than $J_G^I$ and $L_q^I$, consistent with Refs.~\cite{Yamamoto:2013zwa,Yang:2023vsw}.

\begin{figure*}[htbp]
\centering
\includegraphics[width=0.98\textwidth]{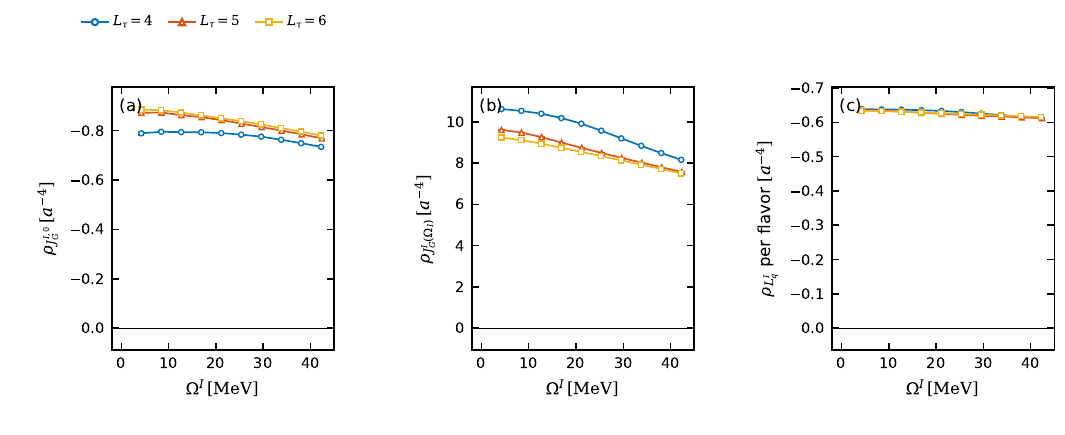}
\caption{\label{fig:rho}Rotational rigidities as functions of the imaginary angular velocity $\Omega^I$, including $\rho_{J_G^{I,0}}$~(panel (a)), $\rho_{J_G^I(\Omega_I)}$~(panel (b)), and $\rho_{L_q^I}$~(panel (c)).}
\end{figure*}
As shown in Fig.~\ref{fig:jgr}, inside the inscribed cylinder, $J_G^I(r)$ and $L_q^I(r)$ are approximately parabolas of $r$ and $s_q^I(r)$ is tiny.
Therefore, the moment of inertia of the matter inside the inscribed cyllinder is expected to approximately has the form $\int dV \rho r^2$ with $\rho$ roughly independent of $r$ (interpreted as the rotational rigidity in Ref.~\cite{Yang:2023vsw}). 
Such behavior indicates that the matter inside the inscribed cylinder is approximately homogeneous in the sense of driving angular momentum. 
After average, $\rho$ can be measured as,
\begin{equation}
\begin{split}
&\rho _{J^I}= \frac{a^{-2}}{(V_{ic}-L_z)L_{\tau}}\sum _{S_{ic}\setminus r=0}\sum _{n_{\tau}}\frac{J^I(n)}{\Omega^I\left(n_x^2+n_y^2\right)}.\\
\end{split}
\label{eq.4.10}
\end{equation}
The denominator excludes the $L_z$ spatial sites on the rotation axis, where the ratio in Eq.~(\ref{eq.4.10}) is undefined. The unit of $\rho$ is the same as that of the mass density, i.e., for a non-relativistic system, $\rho$ is the mass density. For the fermionic curve, $\rho_{L_q^I}$ is reported per flavor; the two-flavor contribution is $N_f\rho_{L_q^I}$.
The rotational rigidities with $\Omega^I>0$ are shown in Fig.~\ref{fig:rho}. 

The magnitudes of $\rho _{J_G^I}$ and $\rho _{L_q^I}$ are both decreasing with the angular velocity, indicating that, the quark matter becomes lighter when rotating faster if the quark matter is homogeneous.
Otherwise, this could also be the result of deformation, where the QCD matter is slightly inwardly contracted under the effect of imaginary rotation.
$\rho _{J_G^I}$ and $\rho _{L_q^I}$ are also measured in Ref.~\cite{Yang:2023vsw}, both the order of magnitude and the behavior that the amplitude of $\rho _{J_G^I}$ decreases with $\Omega^I$ is also observed in Ref.~\cite{Yang:2023vsw}.
In Ref.~\cite{Yang:2023vsw}, the amplitude of $\rho _{L_q^I}$ is much smaller and insensitive to the angular velocity.
The difference is due to that different dynamic fermion~(staggered fermion) is used in Ref.~\cite{Yang:2023vsw}.
In the case of $L_{\tau}=6$, the values of $\rho _{J_G^{I,0}}$ are from $-0.884\pm 0.003a^{-4}$~(when $a\Omega^I=0.00585$) to $-0.7796\pm 0.0003a^{-4}$~(when $a\Omega^I=0.0585$), the values of $\rho _{L_q^I}$ are from $-0.63409\pm 0.00015a^{-4}$~(when $a\Omega^I=0.00585$) to $-0.615505\pm 0.000016a^{-4}$~(when $a\Omega^I=0.0585$). 
For comparison, Ref.~\cite{Yamamoto:2013zwa} reports $\rho _{J_G^I}=-0.94\pm 0.01a^{-4}$ and $\rho _{L_q^I}=-0.60\pm 0.01a^{-4}$. The magnitudes are of the same order.

As shown in Fig.~\ref{fig:sgr}, $s_{G}^{I,0}(r)$ is approximately independent of $r$, and the dependency of $s_{q}^I(r)$ on $r$ is weaker when the lattice spacing is smaller, therefore $s_{G}^{I,0}(r,\Omega^I)$ and $s_{q}^I(r,\Omega^I)$~(at finer lattice spacing) are approximated a function of only $\Omega^I$.
To investigate the relationship between $s_{G,q}$ and $r$, we define another quantity $\xi$ as,
\begin{equation}
\begin{split}
&\xi _{G} = \frac{1}{V_{ic}L_{\tau}}\sum _{S_{ic},n_{\tau}}\frac{\langle s_{G}^{I,0}(n) \rangle}{\Omega^I},\quad
 \xi _{q} = \frac{1}{V_{ic}L_{\tau}}\sum _{S_{ic},n_{\tau}}\frac{\langle s_{q}^I(n) \rangle}{\Omega^I}.\\
\end{split}
\label{eq.4.11}
\end{equation}

\begin{figure*}[htbp]
\centering
\includegraphics[width=0.98\textwidth]{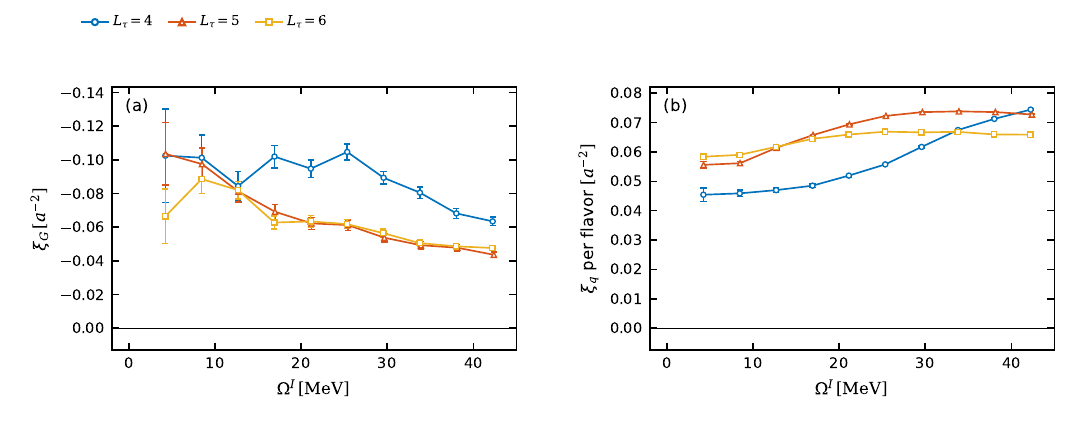}
\caption{\label{fig:xi}Same as Fig.~\ref{fig:rho} but for $\xi_G$~(panel (a)) and $\xi_q$~(panel (b)).}
\end{figure*}
The spin responses are shown in Fig.~\ref{fig:xi}.
For $\Omega^I=\Omega_{\max}^I$ and $L_{\tau}=6$, $\xi _q=0.06587\pm 0.00010 a^{-2}$.

\section{\label{sec:phasediagram}Phase diagram}

\begin{table}[htbp]
\begin{center}
\begin{tabular}{ccccc}
\hline
$\beta$ & $am_{\pi}$ & $am_{\rho}$ & $m_{\pi}/m_{\rho}$ & $a^{-1}({\rm MeV})$ \\
\hline
$4.69$ & $1.6897(08)$ & $1.7371(10)$  & $0.9727$ & $439.2\pm 0.9$ \\
$4.72$ & $1.6805(10)$ & $1.7287(12)$  & $0.9721$ & $441.4\pm 0.9$ \\
$4.75$ & $1.6702(12)$ & $1.7184(15)$  & $0.9720$ & $444.0\pm 1.0$ \\
$4.78$ & $1.6622(10)$ & $1.7115(12)$  & $0.9712$ & $445.8\pm 1.0$ \\
$4.81$ & $1.6489(11)$ & $1.6982(13)$  & $0.9710$ & $449.3\pm 1.0$ \\
$4.84$ & $1.6393(11)$ & $1.6903(14)$  & $0.9698$ & $451.4\pm 1.0$ \\
$4.87$ & $1.6267(11)$ & $1.6781(13)$  & $0.9694$ & $454.7\pm 1.0$ \\
$4.90$ & $1.6142(13)$ & $1.6669(15)$  & $0.9684$ & $457.7\pm 1.0$ \\
$4.93$ & $1.5987(14)$ & $1.6516(17)$  & $0.9680$ & $462.0\pm 1.1$ \\
$4.96$ & $1.5844(16)$ & $1.6387(19)$  & $0.9669$ & $465.6\pm 1.1$ \\
$4.99$ & $1.5691(13)$ & $1.6249(15)$  & $0.9657$ & $469.6\pm 1.1$ \\
$5.02$ & $1.5538(07)$ & $1.6110(09)$  & $0.9645$ & $473.6\pm 1.1$ \\
$5.05$ & $1.4600(16)$ & $1.5141(18)$  & $0.9643$ & $503.9\pm 1.2$ \\
\hline
\end{tabular}
\end{center}
\caption{\label{tab:matching}Simulation parameters and the matching of lattice spacing on a $12^3\times 24$ lattice. $N_{\rm th}+N_{\rm mes}=200+1000$ trajectories are simulated.}
\end{table}

In order to study the phase diagram, we investigate the phase transition at different temperatures, and focus on the Polyakov loop. 
We use a $12^3 \times 3$ lattice with different parameters.
The lattice spacing $a$'s are matched on a $12^3 \times 24$ lattice with periodic boundary condition, $TU_{\rm th}+TU_{\rm mes}=200+1000$ trajectories, the results are listed in Table~\ref{tab:matching}.
We use the parameters with the same hopping parameter $\kappa=0.16$ and different $\beta=4.69\sim 5.05$.
The dynamical spatial extents are approximately $(4.0\text{--}4.5\;{\rm fm})^2\times(4.7\text{--}5.4\;{\rm fm})$.

For each $\beta$ we generate $TU_{\rm th}+(TU'_{\rm th}+TU_{\rm mes})\times (K+1)=300+(100+14900)\times (20+1)$ trajectories on a $12^3\times 3$ lattice; the meanings of $TU_{\rm th}$, $TU_{\rm mes}$ and $K$ are the same as in Sec.~\ref{sec:numeralproperties}.
In this section, $a\Omega_{\max}^I=0.14$ such that for the furthest dynamical site $r\Omega^I = 0.990 < 1$.

\begin{figure}[htbp]
\begin{center}
\includegraphics[width=0.6\hsize]{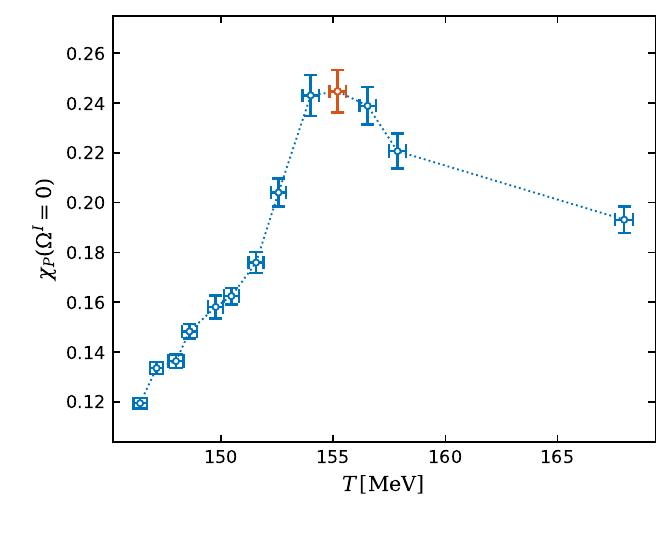}
\end{center}
\caption{\label{fig:nt3chi0}$\chi_P(\Omega^I=0)$ as function of $T$.}
\end{figure}
We use $\chi _P$ defined in Eq.~(\ref{eq.3.2}) to study the phase transition, $\chi _P$ when $\Omega^I=0$ as functions of $T$ is shown in Fig.~\ref{fig:nt3chi0}.
$\chi _P$ peaks at $155.2 \; {\rm MeV}$, which corresponds to $\beta= 4.96$.
In the following the pseudo critical temperature when $\Omega^I=0$ is denoted as $T_c^0$, $T_c^0=155.2 \; {\rm MeV}$.
Note that, $T_c^0$ is the pseudo critical temperature for only the inscribed cylinder and is affected by the Dirichlet boundary condition.
Since the imaginary angular velocity drives the system towards deconfinement, in the following, we consider only the cases with $\beta \leq 4.96$

\begin{table}[htbp]
\begin{center}
\begin{tabular}{cccc}
\hline
$\beta$ & $T$(${\rm MeV}$) & $\Omega_c^I$(${\rm MeV}$) & $v_c^I$\\
\hline
$4.69$ & $146.4 \pm 0.3$ & - & $0.3786$ \\ 
$4.72$ & $147.1 \pm 0.3$ & $61.8\pm 3.1$ & $0.4291$\\
$4.75$ & $148.0 \pm 0.4$ & $52.8\pm 3.1$ & $0.2974$\\
$4.78$ & $148.6 \pm 0.4$ & $53.1\pm 3.1$ & $0.2661$\\
$4.81$ & $149.8 \pm 0.4$ & $40.9\pm 3.1$ & $0.2974$\\
$4.84$ & $150.5 \pm 0.4$ & $37.9\pm 3.2$ & $0.2348$\\
$4.87$ & $151.6 \pm 0.4$ & $44.6\pm 3.2$ & $0.1330$\\
$4.90$ & $152.6 \pm 0.4$ & $28.8\pm 3.2$ & $0.1260$\\
$4.93$ & $154.0 \pm 0.4$ & $29.1\pm 3.2$ & $0.0910$\\
\hline
\end{tabular}
\end{center}
\caption{\label{tab:phasediagram}Temperatures, $\Omega_c^I$'s and $v_c^I$'s corresponding to each $\beta$.}
\end{table}

\begin{figure}[htbp]
\includegraphics[width=1.0\hsize]{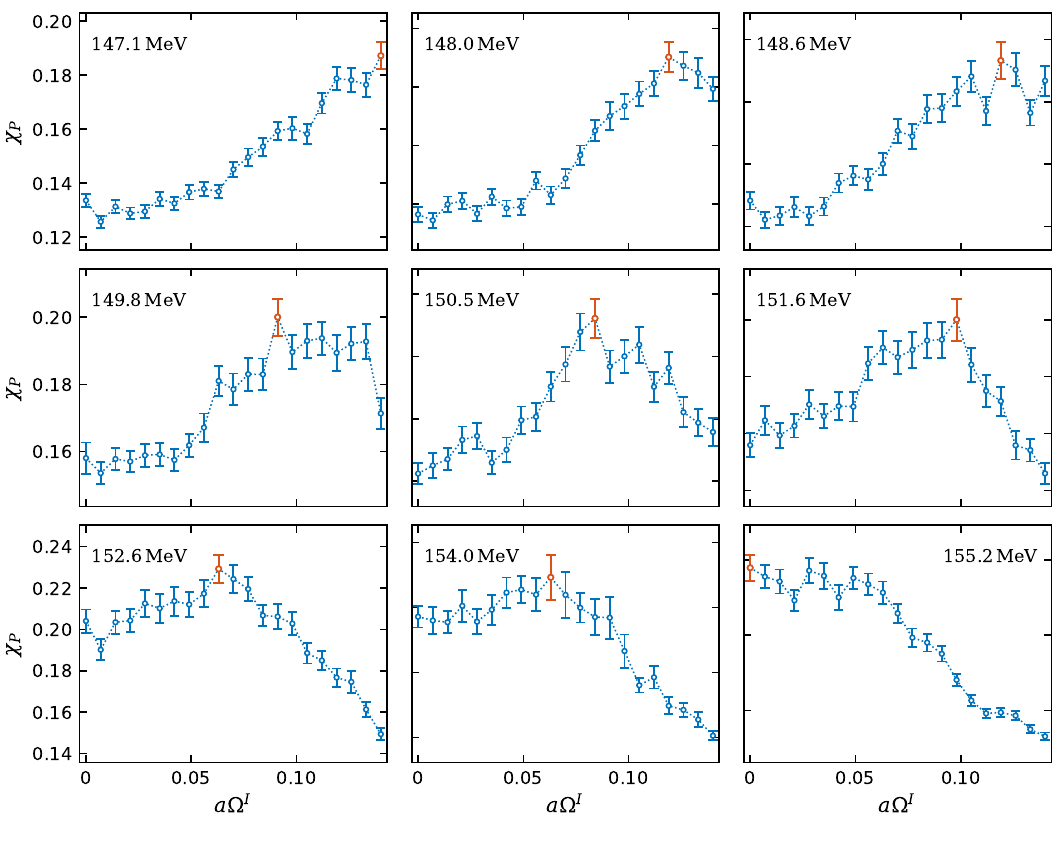}
\caption{\label{fig:nt3chi}$\chi_P$'s as functions of $\Omega^I$ at different temperatures. The panels are arranged sequentially from left to right and from top to bottom, corresponding to the values of $\beta$ ranging from $4.72$ to $4.96$. The peaks are marked in red.}
\end{figure}

\begin{figure}[htbp]
\includegraphics[width=0.48\hsize]{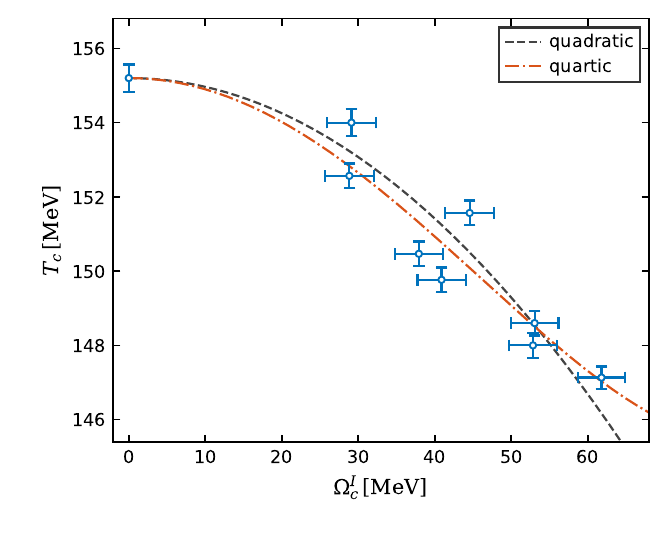}
\includegraphics[width=0.48\hsize]{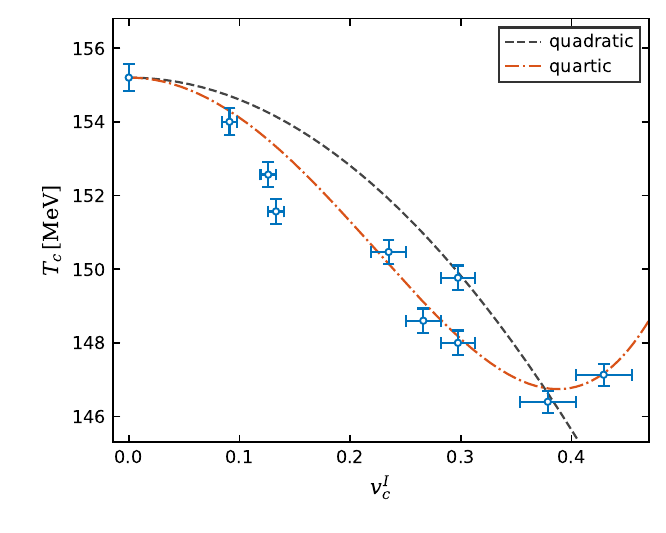}
\caption{\label{fig:phasdiagram}The phase diagram in the $\Omega^I-T$ plane~(the left panel) and $v^I-T$ plane~(the right panel).}
\end{figure}
$\chi _P$ as functions of $a\Omega^I$ at different temperatures are shown in Fig.~\ref{fig:nt3chi}.
The positions of the largest $\chi _P$ are identified as $\Omega_c^I$s.
$\Omega_c^I$s are listed in Table~\ref{tab:phasediagram}.
It can be seen from Fig.~\ref{fig:nt3chi} that, from $\beta =4.96$ to $\beta =4.72$, the positions of the peaks of $\chi _P$ move from smaller $\Omega^I$ to larger $\Omega^I$, i.e., $\Omega_c^I$ decrease with the growth of temperature.
The phase diagram supports the one in Refs.~\cite{Braguta:2020biu,Braguta:2021jgn,Yang:2023vsw}.
The corresponding phase diagram in the $\Omega^I - T$ plane is shown in the left panel of Fig.~\ref{fig:phasdiagram}.

To ensure that the linear velocity does not exceed the speed of light, we cannot increase the angular velocity any further at lower temperatures. 
However, there is a tendency for the critical imaginary angular velocity to be higher at lower temperatures.
Compared with the previous section, the $T_c$'s are larger than $T_c$'s for $L_{\tau}=5$ and $6$ in Sec.~\ref{sec:numeralproperties} at similar temperatures, because the lattice spacings are larger which coincide with the relationship between lattice spacing and $T_c$, $\Omega_c^I$ noticed in the previous section.

\begin{figure}[htbp]
\includegraphics[width=1.0\hsize]{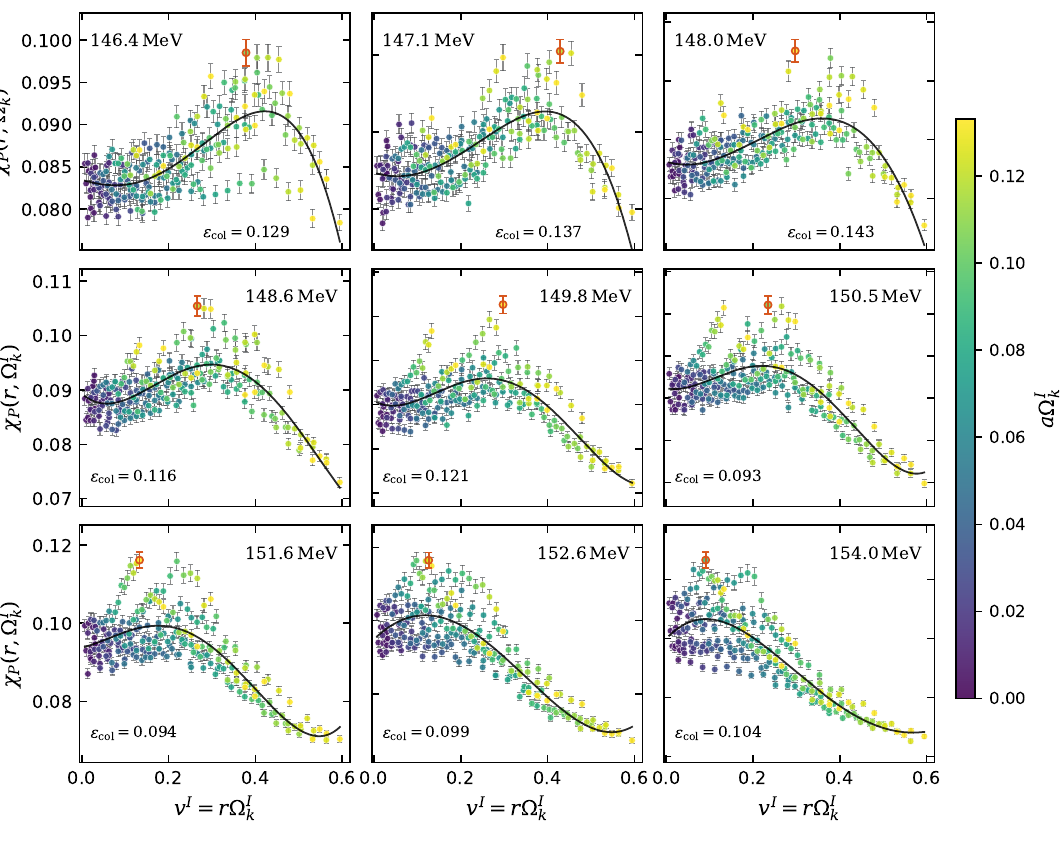}
\caption{\label{fig:nt3chiv}$\chi_P(r,\Omega_k^I)$ as a function of the local velocity $v^I=r\Omega_k^I$ at different temperatures, using the window selected by the same collapse criterion as Fig.~\ref{fig:polyakovro}. Requiring the maximum collapse score among the nine panels to be below $0.15$ gives the selected range $0<a^{-1}r<4.5$ and $\Omega_k^I=\Delta \Omega^I\times k$ with $1\leq k\leq19$. The $v^I$ interval is divided into 10 equal bins when computing $\epsilon_{\rm col}$. The panels are arranged sequentially from left to right and from top to bottom, corresponding to $\beta=4.69$ to $4.93$. The color denotes $a\Omega_k^I$, the black line is a fourth-order polynomial guide to the eye, and the largest point in each panel is marked by a red outline.}
\end{figure}
In Sec.~\ref{sec:n.radialdistribution}, it has been shown that $\chi _P(r,\Omega^I)$ is also approximately a function of linear velocity $v^I=r\Omega^I$.
For the $12^3\times3$ ensembles, applying the same collapse-score criterion inside the inscribed cylinder and requiring the largest score to be below $0.15$ gives the window $0<a^{-1}r<4.5$ and $1\leq k\leq19$; the corresponding $\chi_P(r,\Omega_k^I)$ is shown in Fig.~\ref{fig:nt3chiv}.
We find that the positions of the peaks of $\chi$ move from larger $v^I$ to smaller $v^I$ with the growth of temperature, at least qualitatively.
Accordingly, a phase diagram in the $v^I-T$ plane is also obtained, and shown in the right panel of Fig.~\ref{fig:phasdiagram}.
The $v_c^I$ is independent of the extent of the lattice, therefore, the phase diagram in the $v^I-T$ plane can provide a reference for rotating quark matter with different extents.

The case of being at a negative angular velocity can be equated with the case of being at a positive angular velocity by simply changing the orientation of the observer.
Therefore, scalar observables should be independent of the sign of angular velocity.
Consequently, we assume that $T_c$ is a function of $(\Omega_c^I)^2$ or $(v_c^I)^2$.
When $(\Omega_c^I)^2$ and $(v_c^I)^2$ are small, one can keep only the lowest powers of $(\Omega_c^I)^2$ and $(v_c^I)^2$ in the sense of Taylor expansion.
Therefore, we fit $T_c$ with the following ansatzes,
\begin{equation}
\begin{split}
&T _c(\Omega_c^I) = T_c^0 + \alpha_{\Omega} (\Omega_c^I)^2,\\
&T _c(\Omega_c^I) = T_c^0 + \alpha'_{\Omega} (\Omega_c^I)^2 + \beta'_{\Omega} (\Omega_c^I)^4,\\
&T _c(v_c^I) = T_c^0 + \alpha_{v} (v_c^I)^2,\\
&T _c(v_c^I) = T_c^0 + \alpha'_{v} (v_c^I)^2 + \beta'_{v} (v_c^I)^4.\\
\end{split}
\label{eq.5.1}
\end{equation}
The results are ($\Omega_c^I$ in unit of MeV),
\begin{equation}
\begin{split}
&T _c = 155.2 \;{\rm MeV} - 0.0024 \;{\rm MeV}^{-1} \times (\Omega_c^I)^2,\\
&T _c = 155.2 \;{\rm MeV} - 0.0030 \;{\rm MeV}^{-1} \times (\Omega_c^I)^2 + 2.4\times 10^{-7} \;{\rm MeV}^{-3}\times (\Omega_c^I)^4,\\
&T _c = 155.2 \;{\rm MeV} - 59.8 \;{\rm MeV} \times (v_c^I)^2,\\
&T _c = 155.2 \;{\rm MeV} - 112.5 \;{\rm MeV} \times (v_c^I)^2 + 374.3 \;{\rm MeV} \times (v_c^I)^4,\\
\end{split}
\label{eq.5.2}
\end{equation}
which are shown in Fig.~\ref{fig:phasdiagram}.

\begin{figure}[htbp]
\includegraphics[width=0.48\hsize]{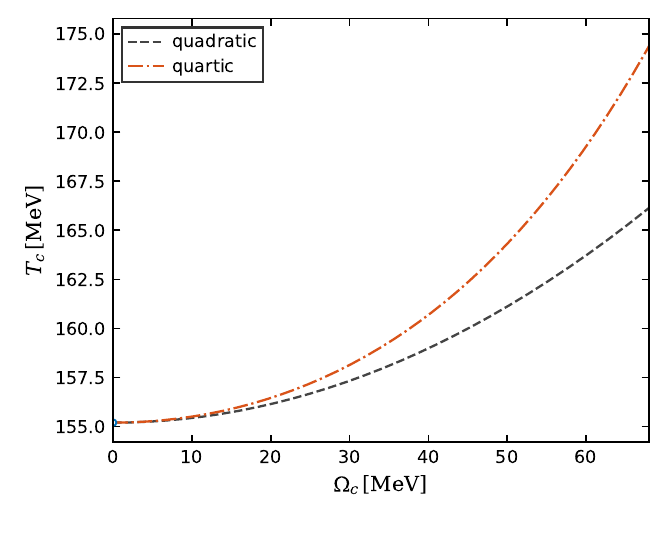}
\includegraphics[width=0.48\hsize]{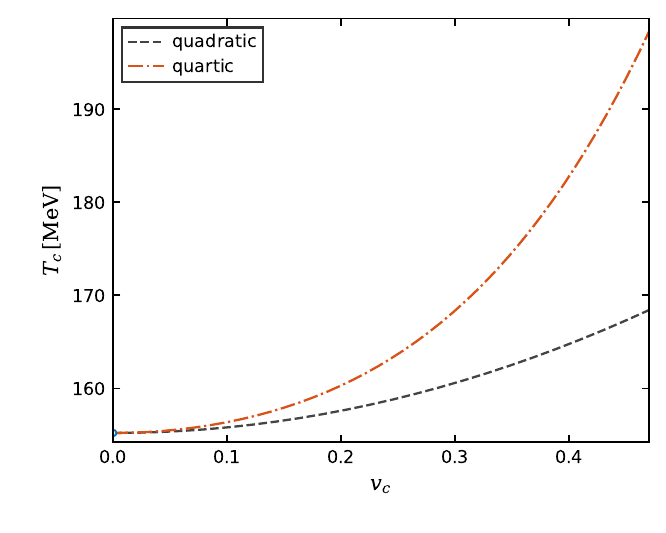}
\caption{\label{fig:phasdiagramr}The phase diagram in the $\Omega -T$ plane~(the left panel) and $v-T$ plane~(the right panel).}
\end{figure}
To obtain the results for real angular velocity, we Wick rotate $\Omega^I$ in Eq.~(\ref{eq.5.2}) back to $\Omega$.
Denote the real linear velocity, the real critical angular velocity and real critical linear velocity as $v$, $\Omega _c$ and $v_c$, respectively, the phase diagram in the $\Omega -T$ and $v-T$ plane are shown in Fig.~\ref{fig:phasdiagramr}.
It is imperative to acknowledge the significant influence of the ansatz employed on the return to the real angular velocity. 
Consequently, further theoretical investigation into rotational phenomena is crucial to enhance our understanding.

\section{\label{sec:summary}Summary}

In this work, we study the rotating QCD matter in the lattice QCD approach.
The rotation is implemented as simulating a rest state in a rotating frame, and the `Euclidean rotation' is applied.
The dynamic $N_f=2$ Wilson Dirac fermion is employed, and the simulation is conducted with Dirichlet boundary condition.
Various properties of the rotating QCD matter are studied.

The phase transition is studied by measuring the Polyakov loop and chiral condensate, with a focus on the Polyakov loop. The effect of the boundary condition is studied, and absolute value of Polyakov loop is found to be enlarged near the boundary.
The study of the Polyakov loop and the susceptibility of Polyakov loop indicates a confinement-deconfinement continuous phase transition, $\Omega_c^I$s are identified as the peaks of the susceptibility of Polyakov loop and listed in Table~\ref{tab:phasetransition1}.
The imaginary rotation drives the system towards deconfinement and towards chiral symmetry restoration.
By simulating on lattices with different lattice spacings, and with all other parameters approximately same to each other, we find $\Omega_c^I$ decreases when the lattice spacing decreases, and become stable when $a^{-1}\sim 600\;{\rm MeV}$.
It is also observed that both the Polyakov loop and the susceptibility of Polyakov loop are approximately functions of linear velocity $v^I=r\Omega^I$.
The chiral restoration induced by imaginary rotation is also observed by using naively defined chiral condensate.

We then study the angular momentum, rotational rigidities, moment of inertia and the decomposition of angular momentum.
It is shown that in the sense of angular momentum, the gauge field and fermion field are approximately homogeneous inside the inscribed cylinder.
The decomposition of angular momentum is studied by fixing the gauge to Coulomb gauge.
We find that, in order to ensure the congruence of the various decompositions, it is essential to deliberate on the function of surface terms.
Consequently, a comprehensive understanding of the contribution of surface terms is paramount for an accurate interpretation of the effects resulting from rotation.

Apart from that, the phase diagram is investigated.
Our result supports the result that the pseudo critical temperature decreases with the imaginary angular velocity, while increases with the real angular velocity, which is found in Refs.~\cite{Braguta:2020biu,Braguta:2021jgn,Yang:2023vsw}.
The relationship between susceptibility of Polyakov loop and linear velocity suggests a phase diagram in the $v^I-T$ plane, which is also studied.

\acknowledgments

X.-G. H. is supported by the  Natural Science Foundation of China (Grant No. 12225502 and No. 12147101), the Natural Science Foundation of Shanghai (Grant No. 20ZR1404100), and the National Key Research and Development Program of China (Grant No. 2022YFA1604900). J.-C. Y. is supported in part by the National Natural Science Foundation of China under Grants Nos.~12575106 and 12147214 and by the Basic Research Projects of Universities in Liaoning Province under Grant No.~LJ212510165024.

\appendix
\section{\label{sec.ap.1}The Hamiltonian corresponding to the rotating action}
In the main text, rotation is implemented by simulating a rest state in a rotating frame. 
Here, we demonstrate the equivalence of this approach with simulating a rotating state in an inertial frame using the transfer matrix method~\cite{Fradkin:1978th,Kogut:1979wt}.
For clarity, we consider a pure $U(1)$ gauge theory as an example. 
In this case, the gauge action in Eq.~\eqref{eq.2.2} can be written as,
\begin{equation}
\begin{split}
&S_G=a_s^3 a_{\tau}\sum _{n}\left\{\sum _{\mu >\nu}\frac{\theta _{\mu\nu}^2}{2}
+\Omega^I\left[x\left(\theta _{\tau x}(n)\theta _{xy}(n)+\theta _{\tau z}(n)\theta _{zy}(n)\right)\right.\right.\\
&\left.\left.-y\left(\theta_{\tau y}(n)\theta _{yx}(n)+\theta_{\tau z}(n)\theta _{zx}(n)\right)\right]
+\frac{(\Omega^I)^2}{2}\left[\left(x\theta _{zy}(n)-y\theta _{zx}(n)\right)^2+r^2\theta ^2_{xy}(n)\right]\right\},\\
\end{split}
\label{eq.ap1.1}
\end{equation}
where $\theta _{\mu\nu}({n})\equiv \left(\Delta _{\mu}\theta _{\nu}(n)/a_{\mu}\right)-\left(\Delta _{\nu}\theta _{\mu}(n)/a_{\nu}\right)$ (To avoid confusion, we use $\theta _{\mu\nu}$ instead of $F_{\mu\nu}$ to denote the $U(1)$ gauge-field strength tensor), and $\Delta _{\mu}\theta _{\nu}(n)\equiv \theta _{\nu}(n)-\theta _{\nu}(n-\mu)$, $r^2=x^2+y^2$, $a_s$ and $a_{\tau}$ are the spatial and temporal lattice spacings, respectively.
In temporal gauge, $\theta _{\tau}=0$ and $\theta _{\tau i}=\Delta _{\tau} \theta _i(n)/a_{\tau}$, and we have,
\begin{equation}
\begin{split}
&S_G=a_s^3a_{\tau}\sum _{n}\left\{\frac{1}{2}\sum _{i >j}\theta _{ij}^2(n)+\frac{1}{2}\left(\frac{\Delta _{\tau}}{a_{\tau}} \theta _x(n)+x\Omega^I\theta _{xy}(n)\right)^2\right.\\
&\left.+\frac{1}{2}\left(\frac{\Delta _{\tau}}{a_{\tau}} \theta _y(n)+y\Omega^I\theta _{xy}(n)\right)^2+\frac{1}{2}\left(\frac{\Delta _{\tau}}{a_{\tau}} \theta _z(n)+x\Omega^I\theta _{zy}(n)-y\Omega^I\theta _{zx}(n)\right)^2\right\}.\\
\end{split}
\label{eq.ap1.2}
\end{equation}
Eq~(\ref{eq.ap1.2}) is a sum of terms which depend on only two neighboring time slices, and therefore the partition function is $Z=\sum_{\{\theta\}}\exp (-S_G)=\sum_{\{\theta\}}\prod _\tau T(\tau+1,\tau)$ with,
\begin{equation}
\begin{split}
&-\log T(\tau+1,\tau)=a_{\tau}a_s^3\sum _{{\bf n}}\left\{\frac{1}{4}\sum _{i >j}\theta _{ij}^2+ \frac{1}{4}\sum _{i >j}{\theta'} _{ij}^2\right.\\
&\left.+\frac{1}{2a_{\tau}^2} \left[
\left(\theta'_x-\theta _x+x\Omega^I a_{\tau}\theta _{xy}\right)^2 +\left(\theta'_y-\theta _y+y\Omega^I a_{\tau}\theta _{xy}\right)^2\right] \right.\\
&\left.+\frac{1}{2a_{\tau}^2}\left(\theta'_z-\theta _z+\Omega^I a_{\tau}\left(x\theta _{zy}-y\theta _{zx}\right)\right)^2 \right\},\\
\end{split}
\label{eq.ap1.3}
\end{equation}
where $\theta ' ({\bf n})= \theta({\bf n}, \tau+1), \theta({\bf n}) = \theta({\bf n},\tau)$.

Introducing the generalized coordinate operators $\hat{\theta}({\bf n})$ and the corresponding generalized momentum operators $\hat{L}({\bf n})$ satisfying $[\hat{L} _i({\bf n}),\hat{\theta} _j({\bf n'})]=-i\delta _{ij}\delta _{{\bf n},{\bf n'}}$, and using
\begin{equation}
\begin{split}
&\langle \theta' | \exp (-\frac{1}{2}\frac{a_{\tau}}{a_s^3} \hat{L}^2 )\exp(ia_{\tau}\hat{L}f(\hat{\theta}))|\theta\rangle  
={\rm const.}\times \exp \left(-\frac{a_s^3}{2a_{\tau}}\left[\theta'-\theta+a_{\tau}f(\theta)\right]^2\right)+\mathcal{O}(a_{\tau}^2),\\
\end{split}
\label{eq.ap1.4}
\end{equation}
where $f(\hat{\theta})$ is an arbitrary function of coordinate operators only, $T(\tau+1,\tau)$ can be written as an operator sandwiched between the $\{\theta'\}$ and $\{\theta\}$ configurations,
\begin{equation}
\begin{split}
&T(\tau+1,\tau)=\langle \theta' |\exp\left\{-a_s^3a_{\tau}\frac{1}{4}\sum_{\bf n}\sum _{i >j}\hat{\theta} _{ij}^2\right\}\\
&\times  \exp\left\{\sum_{\bf n}\left[-\frac{a_{\tau}}{2a_s^3}\sum _i\hat{L}_i^2 + ixa_{\tau}\Omega^I\hat{L}_x\hat{\theta} _{xy}+ iya_{\tau}\Omega^I\hat{L}_y\hat{\theta} _{xy}
+ia_{\tau}\Omega^I\hat{L}_z\left(x\hat{\theta} _{zy}-y\hat{\theta} _{zx}\right)\right] \right\}\\
&\times  \exp\left\{-a_s^3a_{\tau}\frac{1}{4}\sum_{\bf n}\sum _{i >j}\hat{\theta} _{ij}^2\right\}|\theta \rangle + \mathcal{O}(a_{\tau}^2).\\
\end{split}
\label{eq.ap1.5}
\end{equation}
As a result, $T(\tau+1,\tau)=\langle \theta '|\hat{T}|\theta\rangle + \mathcal{O}(a_{\tau}^2)$, with
\begin{equation}
\begin{split}
&\hat{T}=\exp \left\{a_{\tau}\sum_{\bf n}\left(-\frac{1}{2a_s^3}\sum _i\hat{L}_i^2 -a_s^3\frac{1}{2}\sum _{i >j}\hat{\theta} _{ij}^2\right.\right.\\
&\left.\left.+ ix\Omega^I\hat{L}_x\hat{\theta} _{xy}+ iy\Omega^I\hat{L}_y\hat{\theta} _{xy} +i\Omega^I\hat{L}_z\left(x\hat{\theta} _{zy}-y\hat{\theta} _{zx}\right) \right)\right\}.
\end{split}
\label{eq.ap1.6}
\end{equation}
Therefore, the partition function can be written as
\begin{equation}
\begin{split}
&Z=\sum _{\{\theta ^1,\theta ^2,\ldots,\theta^{L_\tau} \}}\langle\theta^1|\hat T|\theta^{L_\tau}\rangle\langle \theta ^{L_{\tau}} |\hat{T}|\theta ^{L_{\tau}-1} \rangle \ldots \langle \theta ^3 | \hat{T}|\theta ^2 \rangle \langle \theta ^2 | \hat{T}|\theta ^1 \rangle ,\\
\end{split}
\label{eq.ap1.7}
\end{equation}
Here $\{\theta^i\}$ denotes the configuration on the temporal slice $\tau_i$.
The first matrix element in Eq.~\eqref{eq.ap1.7} closes the temporal direction periodically, giving $Z={\rm tr}\left[\hat{T}^{L_{\tau}}\right]$.
Compared with $Z={\rm tr}\left[\exp \left(- \hat{H}/T\right)\right]$, the Hamiltonian operator can be read out as
\begin{equation}
\begin{split}
&\hat{H}=\sum _{\bf n}\left\{\frac{1}{2a_s^3}\sum _i\hat{L}_i^2 +a_s^3\frac{1}{2}\sum _{i >j}\hat{\theta} _{ij}^2
- i\Omega^I\left[ (x \hat{L}_x + y \hat{L}_y)\hat{\theta} _{xy}+ \hat{L}_z\left(x\hat{\theta} _{zy}-y\hat{\theta} _{zx}\right) \right]\right\},\\
\end{split}
\label{eq.ap1.8}
\end{equation}
with $T = a_{\tau}^{-1}/L_{\tau}$.
Eq~(\ref{eq.ap1.8}) is nothing but the Hamiltonian for a rotating $U(1)$ system in the inertial frame, $\hat{H}=\hat{H}_0-i\Omega^I \hat{J}^z_G$, with $\hat{H}_0$ the Hamiltonian without rotation, while $\hat J_G^z$ is defined by Eq.~\eqref{eq.ap1.9}.
\begin{equation}
\begin{split}
&\hat{J}^z_G = + \sum_{\bf n}\left( (x \hat{L}_x + y \hat{L}_y)\hat{\theta} _{xy}+ \hat{L}_z\left(x\hat{\theta} _{zy}-y\hat{\theta} _{zx}\right) \right),\\
\end{split}
\label{eq.ap1.9}
\end{equation}
With the conventions $E_i=-F_{ti}$ and $F_{ij}=\epsilon_{ijk}B_k$, the canonical momentum satisfies $\hat L_i/a_s^3=F_{ti}=-E_i$. Therefore, the right-hand side of Eq.~\eqref{eq.ap1.9} is $a_s^3\sum_{\bf n}[{\bf r}\times({\bf E}\times{\bf B})]_z$, confirming that it is the gauge-field angular momentum operator with the sign shown. Since $\Omega=i\Omega^I$, Eq.~\eqref{eq.ap1.8} is precisely the analytic continuation of $\hat H=\hat H_0-\Omega\hat J_G^z$.
This shows that the gauge action in Eq.~(\ref{eq.2.2}), introduced by considering a rest state in a rotating frame, is equivalent to simulating a rotating state in an inertial frame.

For the fermion action, we start from the normal-ordered second-quantized Hamiltonian
\begin{equation}
\begin{split}
&\hat H=\sum_{i,j}a_i^\dagger h_{ij}a_j,\qquad
h=\gamma _0 (\vec{\gamma}\cdot \vec{p} + m) -h_{\Omega},
\end{split}
\end{equation}
where
\begin{equation}
\begin{split}
&h_{\Omega} =\Omega j_z= \Omega \left[-i\left(x\partial_y - y\partial_x\right)+\frac{1}{2}\sigma ^{12} \right].
\end{split}
\end{equation}
Here the gamma matrices are defined in Minkowski space and $p_i=-i\partial_i$. We use the spin convention $\sigma^{12}\equiv \frac{i}{2}[\gamma_1^M,\gamma_2^M]=\operatorname{diag}(\sigma_z,\sigma_z)=2S^z_{4\times4}$.
The indices $i,j$ collectively denote the spatial site, spin, and internal degrees of freedom. Thus,
\begin{equation}
\begin{split}
&h_{\Omega}=\Omega \left({\bf r}\times {\bf p}+{\bf S}_{4\times4}\right)_z.
\end{split}
\end{equation}
The partition function is
\begin{equation}
\begin{split}
&Z={\rm tr}\left[\exp\left(-\frac{\hat H}{T}\right)\right]
=\sum_n\langle n|\exp\left(-\frac{\hat H}{T}\right)|n\rangle.
\end{split}
\end{equation}
Let $\tilde q_i = \tilde{q}(x_i)$ be dimensionless Grassmann numbers sitting on sites and introduce the fermion coherent states
\begin{equation}
\begin{split}
&|\tilde q\rangle = \exp \left(-\sum _i \tilde q _i a_i^{\dagger}\right)|0\rangle,\qquad
 \langle \tilde q' | \tilde q\rangle = \exp \left(\sum _i \tilde q_i^{\prime\dagger}\tilde q_i\right),\qquad
 \int d (\tilde q^{\dagger},\tilde q)e^{-\sum_i\tilde q_i^{\dagger}\tilde q_i}|\tilde q\rangle\langle\tilde q|=1.
\end{split}
\end{equation}
Then
\begin{equation}
\begin{split}
&Z=\sum_n\langle n|\exp\left(-\frac{\hat H}{T}\right)|n\rangle
=\int d(\tilde q^\dagger,\tilde q)e^{-\sum_i\tilde q_i^\dagger\tilde q_i}
\sum_n\langle n|\tilde q\rangle\langle\tilde q|\exp\left(-\frac{\hat H}{T}\right)|n\rangle.
\end{split}
\end{equation}
For Grassmann numbers, $\langle n|\tilde q\rangle\langle\tilde q|n\rangle
=\langle-\tilde q|n\rangle\langle n|\tilde q\rangle$, and hence
\begin{equation}
\begin{split}
&Z=\int d(\tilde q^\dagger,\tilde q)e^{-\sum_i\tilde q_i^\dagger\tilde q_i}
\sum_n\langle-\tilde q|\exp\left(-\frac{\hat H}{T}\right)|n\rangle\langle n|\tilde q\rangle\\
&=\int d(\tilde q^\dagger,\tilde q)e^{-\sum_i\tilde q_i^\dagger\tilde q_i}
\langle-\tilde q|\exp\left(-\frac{\hat H}{T}\right)|\tilde q\rangle.
\end{split}
\end{equation}
We insert $L_\tau-1$ complete sets of coherent states and divide the exponential into $L_\tau$ pieces:
\begin{equation}
\begin{split}
&Z=\int d(\tilde q^\dagger(\tau_0),\tilde q(\tau_0))
e^{-\sum_{x_i}\tilde q^\dagger(\tau_0,x_i)\tilde q(\tau_0,x_i)}
\langle-\tilde q(\tau_0)|e^{-\hat H/T}|\tilde q(\tau_0)\rangle\\
&=\int d(\tilde q^\dagger(\tau_0),\tilde q(\tau_0))
d(\tilde q^\dagger(\tau_1),\tilde q(\tau_1))
d(\tilde q^\dagger(\tau_2),\tilde q(\tau_2))\ldots\\
&\quad\times e^{-\sum_{x_i}\tilde q^\dagger(\tau_0,x_i)\tilde q(\tau_0,x_i)}
e^{-\sum_{x_j}\tilde q^\dagger(\tau_1,x_j)\tilde q(\tau_1,x_j)}
e^{-\sum_{x_k}\tilde q^\dagger(\tau_2,x_k)\tilde q(\tau_2,x_k)}\ldots\\
&\quad\times\langle-\tilde q(\tau_0)|\ldots|\tilde q(\tau_2)\rangle\langle\tilde q(\tau_2)|e^{-\hat H/(L_\tau T)}|\tilde q(\tau_1)\rangle\langle\tilde q(\tau_1)|e^{-\hat H/(L_\tau T)}|\tilde q(\tau_0)\rangle.
\end{split}
\end{equation}
Let $a_\tau=1/(L_\tau T)$. For the normal-ordered quadratic Hamiltonian above, the short-time kernel is
\begin{equation}
\begin{split}
&\langle\tilde q(\tau_i)|e^{-a_\tau\hat H}|\tilde q(\tau_j)\rangle
=\langle\tilde q(\tau_i)|\tilde q(\tau_j)\rangle
\exp[-a_\tau\mathcal H(\tau_i,\tau_j)]+\mathcal O(a_\tau^2),\\
&\mathcal H(\tau_i,\tau_j)
\equiv\frac{\langle\tilde q(\tau_i)|\hat H|\tilde q(\tau_j)\rangle}
{\langle\tilde q(\tau_i)|\tilde q(\tau_j)\rangle}
=\sum_{m,n}\tilde q_m^\dagger(\tau_i)h_{mn}\tilde q_n(\tau_j).
\end{split}
\end{equation}
We now introduce the dimensionful fermion field $q$ through
$\tilde q_i(\tau)=a_s^{3/2}q(\tau,{\bf x}_i)$ and absorb the field-independent Jacobian into the normalization of $Z$. Then
\begin{equation}
\begin{split}
&\mathcal H(\tau_i,\tau_j)=a_s^3\sum_xq^\dagger(\tau_i,x)h q(\tau_j,x),\\
&Z=\int\mathcal D(q^\dagger,q)\prod_\tau\Bigl\{
\exp\left[a_s^3\sum_x\left(q^\dagger(\tau+a_\tau,x)-q^\dagger(\tau,x)\right)q(\tau,x)\right]\exp[-a_\tau\mathcal H(\tau+a_\tau,\tau)]\Bigr\},\\
&q(\tau_0+a_{\tau}L_{\tau})=-q(\tau_0),\qquad
q^\dagger(\tau_0+a_{\tau}L_{\tau})=-q^\dagger(\tau_0).
\end{split}
\end{equation}
The last line gives the anti-periodic boundary conditions in the time direction, inherited from the fermionic trace
$\langle-\tilde q|e^{-\hat H/T}|\tilde q\rangle$. Defining $\partial_\tau q(\tau,x)\equiv[q(\tau+a_\tau,x)-q(\tau,x)]/a_\tau$
and $\bar q\equiv q^\dagger\gamma_0$, and rearranging the temporal terms gives
\begin{equation}
\begin{split}
&Z=\int\mathcal D(q^\dagger,q)
\exp\left[-a_\tau a_s^3\sum_{\tau,x}
\bar q(\tau+a_\tau,x)\gamma_0\partial_\tau q(\tau,x)\right]
\exp\left[-a_\tau\sum_\tau\mathcal H(\tau+a_\tau,\tau)\right].
\end{split}
\end{equation}
Therefore $\int\mathcal D(q^\dagger,q)e^{-S_F}$ gives,
\begin{equation}
\begin{split}
&S_F=a_\tau\sum_\tau\left[a_s^3\sum_x
\bar q(\tau+a_\tau,x)\gamma_0\partial_\tau q(\tau,x)
+\mathcal H(\tau+a_\tau,\tau)\right].
\end{split}
\end{equation}
In the continuum-time limit, $q^\dagger(\tau+a_\tau,{\bf x})=q^\dagger(\tau,{\bf x})+\mathcal O(a_\tau)$, and hence
\begin{equation}
\begin{split}
&\mathcal H(\tau+a_\tau,\tau)=a_s^3\sum_xq^\dagger(\tau+a_\tau,x)h q(\tau,x)\\
&\approx a_s^3\sum_xq^\dagger(\tau,x)
\left[\gamma_0(\vec\gamma\cdot\vec p+m)-h_\Omega\right]q(\tau,x)\\
&=a_s^3\sum_x\bar q(\tau,x)\left[\sum_{i=x,y,z}\gamma_i^M(-i\partial_i)+m
+i\Omega\gamma_0(x\partial_y-y\partial_x)-\frac{\Omega}{2}\gamma_0\sigma^{12}\right]q(\tau,x)\\
\end{split}
\end{equation}
Using $\gamma_i^E=-i\gamma_i^M$ and $\gamma_4^E=\gamma_0^M$,
\begin{equation}
\begin{split}
&S_F=a_\tau a_s^3\sum_{\tau,x}\bar q(\tau,x)\biggl[
\sum_\mu\gamma_\mu^E\partial_\mu+m
+i\Omega\gamma_4^E(x\partial_y-y\partial_x)
-\frac{\Omega}{2}\gamma_4^E\sigma^{12}\biggr]q(\tau,x).
\end{split}
\end{equation}
For imaginary rotation, using $\Omega=i\Omega^I$ and $\sigma_E^{12}=-\sigma^{12}$ gives
\begin{equation}
\begin{split}
&S_F=a_\tau a_s^3\sum_{\tau,x}\bar q(\tau,x)\biggl[
\sum_\mu\gamma_\mu^E\partial_\mu+m
+\Omega^I\gamma_4^E(y\partial_x-x\partial_y)
+\frac{i\Omega^I}{2}\gamma_4^E\sigma_E^{12}\biggr]q(\tau,x).
\end{split}
\end{equation}
Restoring the gauge interaction through $\partial_\mu\to D_\mu$, this reproduces the fermion operator in Eq.~\eqref{eq.2.2}.
\section{\label{sec:n.decomposition}Decomposition of the angular momentum}

The decomposition of the angular momentum reveals the importance of the surface effect of rotation.
When the boundary flux vanishes, the equivalence ${\bf J}_{Ji}={\bf J}_{Chen}$ gives ${\bf J}_G={\bf L}_{G,chen}+{\bf s}_G+\sum _{N_f}{\bf L}_{q,pot}$, with
\begin{equation}
\begin{split}
&{\bf L}_{G,chen}= \sum _a\int d^3x \sum _{j=x,y,z}E^{aj} \left({\bf r}\times {\bf D}_{pure}\right) A_{phys}^{aj}, \\
&{\bf L}_{q,pot}=-g_{YM}\int d^3x \psi ^{\dagger}{\bf r}\times {\bf A}_{phys}\psi ,\\
\end{split}
\label{eq.4.12}
\end{equation}
where ${\bf D}_{pure}\equiv \nabla + ig_{YM}\left[{\bf A}_{pure}, \cdot \right]$, ${\bf J}_G$ and ${\bf s}_G$ are defined in Eq.~(\ref{eq.4.2}).

$L_{G,chen}^I(n)$ can be measured as,
\begin{equation}
\begin{split}
&L_{G,chen}^{I,0}(n)=a^{-3}\frac{\beta}{N_c}\sum _{j=x,y,z}{\rm tr}\Bigl[\{U_{4j}(n)\}_{TA}\left(n_x \hat{A}_{phys,yj}-n_y\hat{A}_{phys,xj}\right)\Bigr],\\
&L_{G,chen}^{I,\Omega}(n)=a^{-3}\frac{\beta}{N_c}\sum _{j=x,y,z}{\rm tr}\left[\hat C_j(n)\left(n_x \hat{A}_{phys,yj}(n)-n_y\hat{A}_{phys,xj}(n)\right)\right],\\
\end{split}
\label{eq.4.13}
\end{equation}
with,
\begin{equation}
\begin{split}
\hat A_{phys,\mu\nu}(n)\equiv{}&
U_{\mu}(n)\hat A_{phys,\nu}(n+\mu)U_{\mu}^{\dagger}(n)-\hat A_{phys,\nu}(n)\\
&-\left[\hat A_{phys,\mu}(n),\hat A_{phys,\nu}(n)\right],
\end{split}
\label{eq.4.14}
\end{equation}
and $\hat C_j(n)$ defined in Eq.~(\ref{eq.4.2c}).
With $\hat A_{phys,\nu}=iaA_{phys,\nu}$, the commutator-subtracted difference satisfies $\hat A_{phys,\mu\nu}=ia^2D_{pure,\mu}A_{phys,\nu}+\mathcal{O}(a^3)$. The subtraction removes the physical-field contribution to the connection while preserving gauge covariance at the site $n$.
The continuum equivalence of the two decompositions uses Gauss's law, ${\bf L}_{G,pot}=\sum _{N_f}{\bf L}_{q,pot}$, together with the boundary conditions discussed below.
The gauge-potential term at finite imaginary angular velocity is defined with the same rotating electric field as the other gauge observables,
\begin{equation}
\begin{split}
&L_{G,pot}^{I,0}=\frac{2}{g_{YM}^2}\int d^3x\,{\rm tr}\left[(D_iE_i^I)(xA_{phys,y}-yA_{phys,x})\right],\\
&L_{G,pot}^{I,\Omega}=-\frac{2}{a g_{YM}^2}\int d^3x\,{\rm tr}\left[(D_iC_i)(xA_{phys,y}-yA_{phys,x})\right].
\end{split}
\label{eq.4.15a}
\end{equation}
Here $E_i^I=-F_{4i}$ and repeated $i$ is summed. 
The lattice implementation is
\begin{equation}
\begin{split}
&L_{G,pot}^{I,0}(n)=a^{-3}\frac{\beta}{N_c}{\rm tr}\left[ \left\{\sum_{i=x,y,z}U_{4,i}(n)U_{4,-i}(n)\right\}_{TA}\hat R(n)\right],\\
&L_{G,pot}^{I,\Omega}(n)=a^{-3}\frac{\beta}{N_c}{\rm tr}\left[\widehat{\mathcal D}_i \hat{C}_i(n)\hat R(n)\right],
\end{split}
\label{eq.4.15b}
\end{equation}
with
\begin{equation}
\begin{split}  
&\hat R(n)\equiv n_x\hat A_{phys,y}(n)-n_y\hat A_{phys,x}(n),\\
&\widehat{\mathcal D}_i X(n)\equiv U_i(n)X(n+i)U_i^\dagger(n)-X(n).
\end{split}
\end{equation}
The plaquette product and $\widehat{\mathcal D}_i\hat C_i(n)$ both transform covariantly at the site $n$, as does $\hat R(n)$, so the traces in Eq.~(\ref{eq.4.15b}) are gauge invariant at finite lattice spacing.

\begin{figure}[htbp]
\begin{center}
\includegraphics[width=0.98\textwidth]{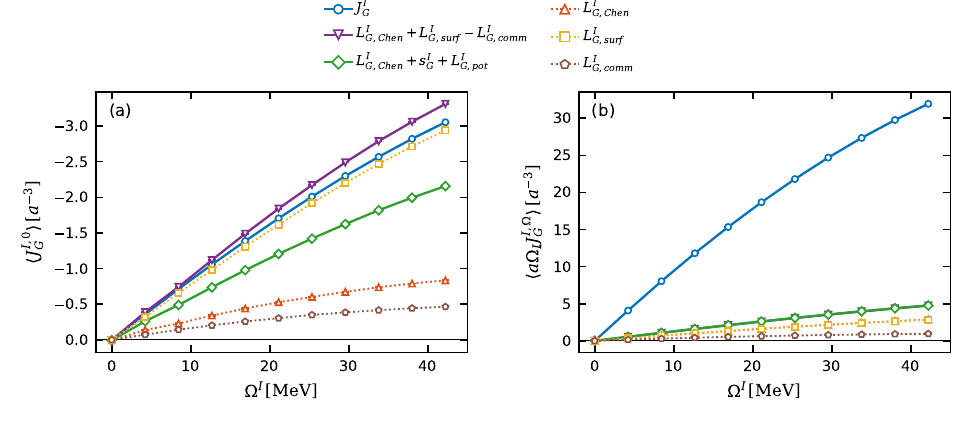}
\caption{\label{fig:decompose}
$\langle J_{G}^{I}\rangle$ compared with the gauge-field decomposition inside the inscribed cylinder for $L_{\tau}=6$. 
The left panel shows the $J^{I,0}$ contributions and the right panel the $a\Omega_IJ^{I,\Omega}$ contributions. 
Besides the individual $L_{G,Chen}^{I}$, $L_{G,surf}^{I}$ and $L_{G,comm}^{I}$, the figure shows the combination $L_{G,Chen}^{I}+L_{G,surf}^{I}-L_{G,comm}^{I}$, which is the decomposition that holds in finite volume, and the combination $L_{G,Chen}^{I}+s_G^{I}+L_{G,pot}^{I}$, which is the one obtained by dropping the surface term.}
\end{center}
\end{figure}
The comparison of ${\bf J}_G$ with ${\bf L}_{G,chen}+{\bf s}_G+{\bf L}_{G,pot}$ is shown in Fig.~\ref{fig:decompose}. 
It can be seen that ${\bf J}_G$ does not fit well with ${\bf L}_{G,chen}+{\bf s}_G+{\bf L}_{G,pot}$, which is due to the surface term neglected in the decomposition.
With $X^{ij}\equiv E^i\epsilon_{jkl}r^kA^l$, in Coulomb gauge,
\begin{equation}
\begin{split}
&\partial _i X^{ij}=(\nabla \cdot {\bf E}) ({\bf r}\times {\bf A})^j + \sum _i E^i \epsilon _{jkl} \delta _{ki} A^l + \sum _i E^i \epsilon _{jkl} r^k (\partial _i A^l),\\
\end{split}
\label{eq.4.16}
\end{equation}
is a surface term, and $\int _V d^3x \partial _i X^{ij}={\bf L}_{G,pot}^j + {\bf s}_G^j - {\bf L}_{G,surf}^j  + {\bf L}_{G,comm}^j$ with,
\begin{equation}
\begin{split}
{\bf L}^j_{G,surf}&=-\sum _a\sum _{i,k,l=x,y,z}\int d^3x E_i^a \epsilon _{jkl} r^k (\partial _i A_{phys,l}^a),\\
{\bf L}^z_{G,comm}&=\frac{2}{g_{YM}^2}\int d^3x\,{\rm tr}\left[(\partial _iE_i)(xA_{phys,y}-yA_{phys,x})\right]-{\bf L}^z_{G,pot}\\
&=-\frac{2i}{g_{YM}^2}\int d^3x\sum_{i=x,y,z}{\rm tr}\left[E_i[xA_{phys,y}-yA_{phys,x},A_{phys,i}]\right].
\end{split}
\label{eq.4.17}
\end{equation}
where the first term in ${\bf L}_{G,comm}$ is just ${\bf L}_{G,pot}$ with $D_i$ replaced by $\partial _i$.
The decomposition is therefore using $\int d^3x \partial _i X^{ij} = 0$ and ${\bf L}_{G,pot}=\sum _{N_f}{\bf L}_{q,pot}$, one have ${\bf J}_G=\sum _{N_f}{\bf L}_{q,pot} + {\bf s}_G +{\bf L}_{G,chen}$.
However, in the case of finite volume, $\int d^3x \partial _i X^{ij} \neq 0$. In this case ${\bf J}_G= {\bf L}_{G,surf}+{\bf L}_{G,Chen}-{\bf L}_{G,comm}$.
In order to investigate the effect of surface term, ${\bf L}_{G,surf}$ and ${\bf L}_{G,comm}$ should also be measured.

In Coulomb gauge, the lattice surface and commutator operators use
\begin{equation}
\begin{split}
&L_{G,surf}^{I,0}(n)=-a^{-3}\frac{\beta}{N_c}\sum _{i=x,y,z}{\rm tr}\Bigl[\{U_{4i}(n)\}_{TA}\left(n_x \hat{A}_{phys,iy}(n)-n_y\hat{A}_{phys,ix}(n)\right)\Bigr],\\
&L_{G,surf}^{I,\Omega}(n)=-a^{-3}\frac{\beta}{N_c}\sum _{i=x,y,z}{\rm tr}\left[\hat C_i(n)\left(n_x \hat{A}_{phys,iy}(n)-n_y\hat{A}_{phys,ix}(n)\right)\right],\\
&L_{G,comm}^{I,0}(n)=a^{-3}\frac{\beta}{N_c}\sum_{i=x,y,z}{\rm tr}\Bigl[\{U_{4i}(n)\}_{TA}[\hat A_{phys,i}(n),\hat R(n)]\Bigr],\\
&L_{G,comm}^{I,\Omega}(n)=a^{-3}\frac{\beta}{N_c}\sum_{i=x,y,z}{\rm tr}\left[\hat C_i(n)[\hat A_{phys,i}(n),\hat R(n)]\right].
\end{split}
\label{eq.4.18}
\end{equation}
The comparison of ${\bf J}_G$ with ${\bf L}_{G,chen}+{\bf L}_{G,surf}-{\bf L}_{G,comm}$ is also shown in Fig.~\ref{fig:decompose}.
The decomposition with a surface term agrees reasonably well for $J^{I,0}$, but the explicit-rotation contribution $a\Omega_IJ_G^{I,\Omega}$ shows a much larger mismatch between the lattice operators.
To reduce the discretization errors, we use a `half-angle' discretization.

The problem is a mismatch between two lattice representations of the same continuum field strength.
The diagonal plaquette terms in $J_G^{I,\Omega}$, Eq.~(\ref{eq.4.3}), involve $1-\cos\theta$. This motivates the dimensionless anti-Hermitian half-angle field
\begin{equation}
\hat F_{\mu\nu}(n)\equiv 2\left\{U_{\mu\nu}(n)^{1/2}\right\}_{TA},
\label{eq.4.19}
\end{equation}
with $U^{1/2}$ the principal square root. In Eq.~(\ref{eq.4.20}), the half-angle $\hat C_i$ replaces the clover-TA $\hat C_i$ of Eq.~(\ref{eq.4.2c}).
For plaquette eigenphases $\theta_\alpha$, the eigenvalues before trace subtraction are $2i\sin(\theta_\alpha/2)$, and $[2\sin(\theta_\alpha/2)]^2=2(1-\cos\theta_\alpha)$. The traceless projection and the chair terms prevent this relation from being an exact identity for the full $J_G^{I,\Omega}$.
On the other side, Eqs.~(\ref{eq.4.13}) and (\ref{eq.4.18}) use the dimensionless link field $\hat A_{phys,\mu}=\{U_\mu\}_{TA}$ and its forward full-link covariant difference $\hat A_{phys,\mu\nu}$ in Eq.~(\ref{eq.4.14}).
The relative difference between $\sin\theta$ and $2\sin(\theta/2)$ starts at $O(\theta^2)$ and can be large for rough plaquettes.
The $\Omega$ coefficients in Eqs.~(\ref{eq.4.13}) and (\ref{eq.4.18}) use the spatial clover average of Eq.~(\ref{eq.4.2c}), whereas their zero-order electric field and the half-angle field use single forward plaquettes.

The cure is to use one and the same field strength, Eq.~(\ref{eq.4.19}), everywhere in the decomposition.
Nothing else is changed.
$\hat A_{phys}$, the forward full-link covariant difference $\hat A_{phys,\mu\nu}$ of Eq.~(\ref{eq.4.14}), the lever arms $n_x,n_y$, the normalisation $\beta/N_c$ and the region definitions, are retained from Eqs.~(\ref{eq.4.13}) and (\ref{eq.4.18}).
Concretely, the dimensionless lattice electric and magnetic fields and the rotation-induced combination $\hat{C}_i$ become
\begin{equation}
\begin{split}
&\hat E_i(n)\equiv -\hat F_{\tau i}(n)=-2\left\{U_{\tau i}(n)^{1/2}\right\}_{TA},\qquad
 (\hat B_x,\hat B_y,\hat B_z)=(-\hat F_{zy},\hat F_{zx},\hat F_{xy}),\\
&\hat C_x=n_x\hat F_{xy},\qquad \hat C_y=n_y\hat F_{xy},\qquad
 \hat C_z=n_x\hat F_{zy}-n_y\hat F_{zx}.
\label{eq.4.20}
\end{split}
\end{equation}
As a consequence,
\begin{equation}
\begin{split}
&L_{G,hf,Chen}^{I,0}(n)=-a^{-3}\frac{\beta}{N_c}\sum_{j=x,y,z}{\rm tr}\left[\hat E_j(n)\left(n_x\hat A_{phys,yj}(n)-n_y\hat A_{phys,xj}(n)\right)\right],\\
&L_{G,hf,Chen}^{I,\Omega}(n)=a^{-3}\frac{\beta}{N_c}\sum_{j=x,y,z}{\rm tr}\left[\hat C_j(n)\left(n_x\hat A_{phys,yj}(n)-n_y\hat A_{phys,xj}(n)\right)\right],\\
&L_{G,hf,surf}^{I,0}(n)=a^{-3}\frac{\beta}{N_c}\sum_{i=x,y,z}{\rm tr}\left[\hat E_i(n)\left(n_x\hat A_{phys,iy}(n)-n_y\hat A_{phys,ix}(n)\right)\right],\\
&L_{G,hf,surf}^{I,\Omega}(n)=-a^{-3}\frac{\beta}{N_c}\sum_{i=x,y,z}{\rm tr}\left[\hat C_i(n)\left(n_x\hat A_{phys,iy}(n)-n_y\hat A_{phys,ix}(n)\right)\right],
\label{eq.4.21}
\end{split}
\end{equation}
The half-angle gauge-spin operators follow from the gauge-spin contraction in Eq.~(\ref{eq.4.5}) using the half-angle fields of Eq.~(\ref{eq.4.20}),
\begin{equation}
\begin{split}
&s_{G,hf}^{I,0}(n)=-a^{-3}\frac{\beta}{N_c}{\rm tr}\left[\hat E_x(n)\hat A_{phys,y}(n)-\hat E_y(n)\hat A_{phys,x}(n)\right],\\
&s_{G,hf}^{I,\Omega}(n)=a^{-3}\frac{\beta}{N_c}{\rm tr}\left[\hat C_x(n)\hat A_{phys,y}(n)-\hat C_y(n)\hat A_{phys,x}(n)\right].
\end{split}
\end{equation}
Half-angle versions of the potential and commutator terms can be defined using the same $\hat E_i$ and $\hat C_i$ of Eq.~(\ref{eq.4.20}),
\begin{equation}
\begin{split}
&L_{G,hf,pot}^{I,0}(n)=-a^{-3}\frac{\beta}{N_c}{\rm tr}\left[\left(\sum_{i=x,y,z}\widehat{\mathcal D}_i\hat E_i(n)\right)\hat R(n)\right],\\
&L_{G,hf,pot}^{I,\Omega}(n)=a^{-3}\frac{\beta}{N_c}{\rm tr}\left[\left(\sum_{i=x,y,z}\widehat{\mathcal D}_i\hat C_i(n)\right)\hat R(n)\right],\\
&L_{G,hf,comm}^{I,0}(n)=-a^{-3}\frac{\beta}{N_c}\sum_{i=x,y,z}{\rm tr}\left[\hat E_i(n)[\hat A_{phys,i}(n),\hat R(n)]\right],\\
&L_{G,hf,comm}^{I,\Omega}(n)=a^{-3}\frac{\beta}{N_c}\sum_{i=x,y,z}{\rm tr}\left[\hat C_i(n)[\hat A_{phys,i}(n),\hat R(n)]\right].
\end{split}
\label{eq.4.21pc}
\end{equation}
The replacement must not destroy gauge invariance, and it can be verified.

\begin{table}[htbp]
\begin{center}
\caption{\label{tab:halfangle}Residual fractions of the decomposition at the largest angular velocity, inside the inscribed cylinder, in per cent, for $L_{\tau}=4$, $5$ and $6$. $Q_1=(\langle J_G\rangle-\langle L_{G,surf}+L_{G,chen}-L_{G,comm}\rangle)/\langle J_G\rangle$ measures the decomposition that keeps the surface term, and $Q_2=(\langle J_G\rangle-\langle L_{G,chen}+s_G+L_{G,pot}\rangle)/\langle J_G\rangle$ the one that drops it. The superscript $I,0$ and $I,\Omega$ refers to $J^{I,0}$ and $a\Omega _I J^{I,\Omega}$ contributions, respectively. 
The subscript $hf$ marks the half-angle operators.}
\begin{tabular}{c|cccc|cccc}
\hline\hline
$L_\tau$ & $Q_1^{I,0}$ & $Q_1^{I,\Omega}$ & $Q_{1,hf}^{I,0}$ & $Q_{1,hf}^{I,\Omega}$ & $Q_{2}^{I,0}$ & $Q_2^{I,\Omega}$ & $Q_{2,hf}^{I,0}$ & $Q_{2,hf}^{I,\Omega}$\\
\hline
4 & $-5.1\%$ & $85.8\%$ & $-38.2\%$ & $9.1\%$ & $32.6\%$ & $85.6\%$ & $84.5\%$ & $66.5\%$\\
5 & $-8.1\%$ & $85.2\%$ & $-38.4\%$ & $5.6\%$ & $29.8\%$ & $85.1\%$ & $89.6\%$ & $66.4\%$\\
6 & $-8.4\%$ & $85.1\%$ & $-38.2\%$ & $5.1\%$ & $29.3\%$ & $85.1\%$ & $90.1\%$ & $66.5\%$\\
\hline\hline
\end{tabular}
\end{center}
\end{table}
\begin{figure}[htbp]
\begin{center}
\includegraphics[width=0.98\textwidth]{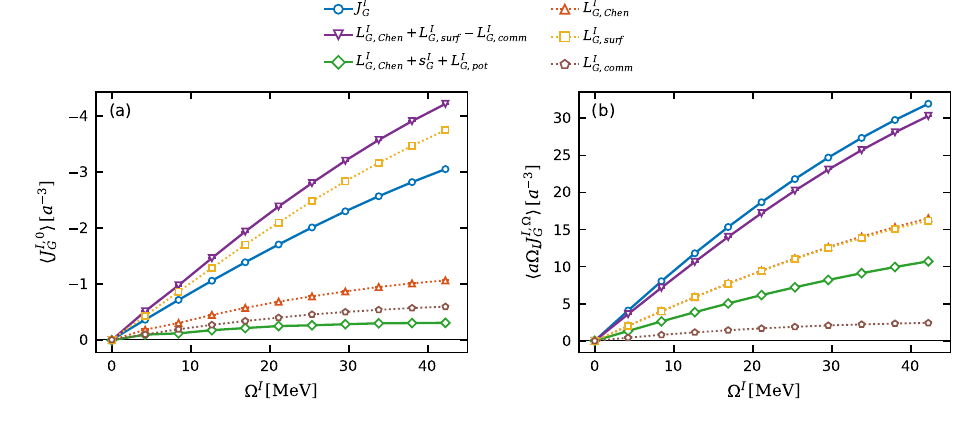}
\caption{\label{fig:halfangle}Same as Fig.~\ref{fig:decompose} but with the half-angle operators.}
\end{center}
\end{figure}
The numerical results of the half-angle decomposition are shown in Fig.~\ref{fig:halfangle}.
Defining $Q_1=\left(\langle J_G\rangle-\left\langle L_{G,\mathrm{surf}}+L_{G,\mathrm{Chen}}-L_{G,\mathrm{comm}}\right\rangle\right)/\langle J_G\rangle$ and $Q_2=\left(\langle J_G\rangle-\left\langle L_{G,\mathrm{Chen}}+s_G+L_{G,\mathrm{pot}}\right\rangle\right)/\langle J_G\rangle$ as the percentage deviations, $Q_{1,2}$ are listed in Table~\ref{tab:halfangle}. 
It can be seen that the relative deviation decreases from about $80\%$ to a few percent, which is a significant improvement.
However, for $J^{I,0}$, the half-angle decomposition increases the relative deviation from about a few percent to about $38\%$.
Unlike the diagonal spatial-plaquette terms in $J_G^{I,\Omega}$, which motivate the half-angle field, $J_G^{I,0}$ is generated by mixed temporal-spatial chair loops, replacing only the electric factor does not match their finite-spacing correlations and can therefore worsen the $J^{I,0}$ agreement.

\section{\label{sec.ap.4}The temperature dependence of the renormalized moment of inertia}

As a quenched-approximation check of the zero-temperature subtraction used in Ref.~\cite{Braguta:2023yjn}, we simulate the pure gauge theory with the standard Wilson plaquette action for $5.6\leq\beta\leq6.5$.
For $L_{\tau}=4$, the deconfinement transition occurs at $\beta_c\simeq5.7$~\cite{Boyd:1996bx}.
The $L_{\tau}=48$ ensembles provide the corresponding approximately zero-temperature reference.
After thermalization cuts, the scan contains 10,850,000 $L_{\tau}=4$ configurations and 1,200,000 $L_{\tau}=48$ configurations in total over the ten values of $\beta$.
This corresponds to 1,085,000 and 120,000 configurations per $\beta$, respectively.
Each simulation batch is retained as an independent replica after its own thermalization cut. Statistical uncertainties are obtained with the multi-replica method using the automatic window with $S=1.5$~\cite{Wolff:2003sm}.

\begin{figure}[htbp]
\centering
\includegraphics[width=0.49\hsize]{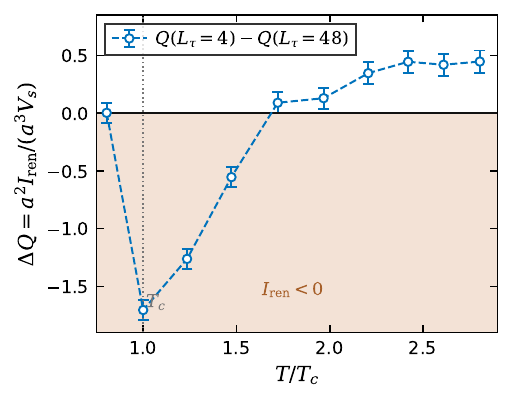}
\includegraphics[width=0.49\textwidth]{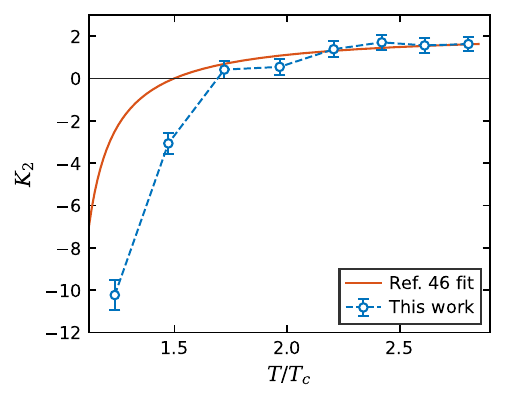}
\caption{\label{fig:inertiaRen}
Left panel shows the dimensionless subtracted moment-of-inertia density $\Delta Q=a^2I_{\rm ren}/(a^3V_s)=Q(L_{\tau}{=}4)-Q(L_{\tau}{=}48)$ as a function of $T/T_c$. 
The vertical dotted line marks $T=T_c$, and the shaded region indicates $I_{\rm ren}<0$. 
Right panel shows the dimensionless moment of inertia $K_2$ obtained from Eq.~\eqref{eq.ap4.5}. 
The dashed line with open circles shows the present $L_{\tau}=4$ Wilson-action result, while the solid line is the central continuum fit $K_2=2.23-1.11/(T/T_c-1)$ reported in Ref.~\cite{Braguta:2023yjn}. 
The point at $T/T_c=1$, where $K_2=-38.7(1.9)$, is omitted because division by the small nonrotating pressure makes $K_2$ ill-conditioned near $T_c$, and the reference fit is singular there.}
\end{figure}
For a rotation axis along the $z$ direction, the moment of inertia is defined as $I=-\partial^2 F/\partial \Omega_z^2$, where $F$ is the Gibbs free energy and $\Omega_z$ the angular velocity.
At $\Omega^I=0$, the estimator follows by writing
\begin{equation}
S_G=S_0+a\Omega^IS_1+\left(a\Omega^I\right)^2S_2,
\label{eq.ap3.4}
\end{equation}
and differentiating $F=-T\ln Z$,
\begin{equation}
\tilde I=-\left.\frac{\partial^2\ln Z}{\partial \left(a\Omega^I\right)^2}\right|_{\Omega _I=0}
=2\langle S_2\rangle-\langle S_1^2\rangle+\langle S_1\rangle^2,
\qquad I=Ta^2\tilde I=\frac{a}{L_\tau}\tilde I.
\label{eq.ap3.5}
\end{equation}
We first calculate the difference between the finite-temperature and approximately zero-temperature ensembles using the normalization of Eq.~\eqref{eq.ap3.5}.
On the lattice we measure the dimensionless quantity
\begin{equation}
\begin{split}
&Q(L_{\tau})\equiv\frac{\tilde{I}(\Omega ^I = 0)}{V}=\frac{a^2 I(\Omega ^I = 0)}{a^3V_s},
\end{split}
\label{eq.ap4.2}
\end{equation}
Here $L_s=12$, $V_s=L_s^3$ and $V=V_sL_{\tau}$ are the dimensionless spatial and four-dimensional lattice volumes, respectively, while $a^3V_s=(aL_s)^3$ is the physical spatial volume.
Thus, $Q$ is dimensionless.
Following Ref.~\cite{Braguta:2023yjn}, we define the subtracted moment of inertia by removing the approximately zero-temperature contribution measured on the $L_{\tau}=48$ ensemble with the same $\beta$,
\begin{equation}
\begin{split}
&\Delta Q\equiv\frac{a^2 I_{\rm ren}}{a^3V_s}=Q(L_{\tau}=4)-Q(L_{\tau}=48).
\end{split}
\label{eq.ap4.3}
\end{equation}
The result is shown in the left panel of Fig.~\ref{fig:inertiaRen}.
The subtraction in Eq.~(\ref{eq.ap4.3}) produces a small but statistically significant temperature dependence of the moment of inertia.
The renormalized moment of inertia is negative in the vicinity of $T_c$.
It then crosses zero around $T/T_c\simeq 1.6$ and becomes positive at high temperature.
This temperature pattern is consistent with the negative moment of inertia of the gluon plasma found in Ref.~\cite{Braguta:2023yjn} using a tree-level improved gauge action, where the moment of inertia was shown to be negative below the ``supervortical'' temperature $T_s=1.50(10)\,T_c$ and positive above it, indicating a rotational instability of the plasma at low temperature.
Within our precision, the sign change occurs at $T/T_c\simeq 1.5$--$1.7$, in agreement with $T_s$ within uncertainties.

To determine the normalization used in Ref.~\cite{Braguta:2023yjn}, we calculate the nonrotating free energy $F_0$ from $S_0$ by the integral method, where $S_0$ is the action at zero angular velocity defined in Eq.~\eqref{eq.ap3.4}.
Using $p=T/\left(a^3V_s\right)\ln Z$, and defining $P\equiv p/T^4$, with $T=1/(aL_{\tau})$,
\begin{equation}
\begin{split}
&P(\beta) = \frac{L_{\tau}^4}{V}\ln Z,\;\;\; \frac{d}{d\beta} P(\beta) = \frac{L_{\tau}^4}{V}\frac{\partial}{\partial \beta}\ln Z.
\end{split}
\end{equation}
For the Wilson action at $\Omega^I=0$, $S_0=\beta {\cal A}$, where ${\cal A}$ is independent of $\beta$, and hence
\begin{equation}
\begin{split}
&\frac{\partial\ln Z}{\partial\beta}=-\left\langle\frac{\partial S_0}{\partial\beta}\right\rangle=-\frac{\langle S_0\rangle}{\beta},\;\;\frac{dP(\beta)}{d\beta}=-L^4_{\tau} \frac{\langle S_0\rangle}{\beta V}.
\end{split}
\end{equation}
Applying the same-$\beta$ zero-temperature subtraction to the action density gives
\begin{equation}
\begin{split}
&\frac{dP(\beta)}{d\beta}=L_{\tau,T}^4G(\beta),\\
&G(\beta)=\left[\frac{\langle S_0(\beta)\rangle_{L_{\tau,0}}}{\beta V_sL_{\tau,0}}-\frac{\langle S_0(\beta)\rangle_{L_{\tau,T}}}{\beta V_sL_{\tau,T}}\right],
\end{split}
\end{equation}
where $L_{\tau,T}=4$, and $L_{\tau,0}=48$.
It follows that
\begin{equation}
\begin{split}
&P(\beta)=P(\beta_0)+L_{\tau,T}^4\int_{\beta_0}^{\beta}d\beta'\,G(\beta').
\end{split}
\label{eq.ap4.pressure.integral}
\end{equation}
We evaluate this integral at the discrete couplings using the trapezoidal rule, taking $\beta_0=5.6$,
\begin{equation}
\begin{split}
&P(\beta_j)=P(5.6)+L_{\tau,T}^4\sum_{i=0}^{j-1}\frac{\beta_{i+1}-\beta_i}{2}\left(G_i+G_{i+1}\right),\qquad G_i\equiv G(\beta_i).
\end{split}
\label{eq.ap4.4}
\end{equation}
Here $\beta_i=5.6+0.1i$. 
For the numerical evaluation, we then set $P(5.6)=0$, neglecting the residual pressure at $T/T_c=0.804$ in the confined phase.
The two ensembles are generated at the same bare coupling $\beta$, so the subtraction is performed at a common lattice spacing, as required for a renormalized quantity.

Using Eq.~\eqref{eq.ap4.3}, $I_{\rm ren}=aV_s\Delta Q$, $R=aL_s/2$, and $F_0=-pa^3V_s=-P(\beta)T^4a^3V_s$. 
Therefore, the dimensionless moment of inertia defined in Ref.~\cite{Braguta:2023yjn} becomes
\begin{equation}
\begin{split}
&K_2\equiv -\frac{I_{\rm ren}}{F_0R^2}= \frac{4L_{\tau,T}^4 \Delta Q}{L_s^2 P(\beta)}.
\end{split}
\label{eq.ap4.5}
\end{equation}

The result is shown in the right panel of Fig.~\ref{fig:inertiaRen}.
At $T/T_c\gtrsim2.2$, our result agrees with the continuum fit of Ref.~\cite{Braguta:2023yjn} within uncertainties. 
The larger negative values at $T/T_c=1.24$ and $1.47$ are localized near the deconfinement transition. 
A quantitative continuum comparison would require additional temporal lattice sizes, since the present result uses the Wilson action at $L_{\tau}=4$, whereas Ref.~\cite{Braguta:2023yjn} uses an improved gauge action and a continuum extrapolation.

\bibliography{rotatingframe}
\bibliographystyle{JHEP}

\end{document}